\documentclass[11pt]{amsart}
\usepackage{amsmath,amssymb,amsthm,mathtools}
\usepackage[margin=1.1in]{geometry}
\usepackage{cite}
\usepackage{hyperref}
\usepackage{enumerate}
\usepackage{tikz}
\usepackage{float}
\usepackage{setspace}

\newtheorem{theorem}{Theorem}[section]
\newtheorem{mainthm}{Theorem}

\newtheorem{proposition}[theorem]{Proposition}
\newtheorem{lemma}[theorem]{Lemma}
\newtheorem{corollary}[theorem]{Corollary}
\theoremstyle{definition}
\newtheorem{definition}[theorem]{Definition}
\newtheorem{remark}[theorem]{Remark}

\newcommand{\Ric}{\operatorname{Ric}}
\newcommand{\Ein}{\operatorname{Ein}}
\newcommand{\tr}{\operatorname{tr}}
\newcommand{\Hess}{\operatorname{Hess}}
\newcommand{\Rm}{\operatorname{Rm}}
\newcommand{\dd}{\mathrm{d}}
\newcommand{\R}{\mathbb{R}}

\newcommand{\cN}{\mathcal{N}}
\newcommand{\cL}{\mathcal{L}}
\newcommand{\ip}[2]{\langle #1,#2\rangle}
\newcommand{\Dirac}{\boldsymbol\delta}
\newcommand{\fg}{\mathfrak g}
\renewcommand{\div}{\operatorname{div}}

\title[Static systems with many black holes]{Static systems with many black holes and positive cosmological constant}
\author[S. McCormick]{Stephen McCormick}
\address{Institutionen f\"or teknikvetenskap och matematik \\
	Lule{\aa} tekniska universitet \\
	971 87 Lule\aa \\
	Sweden} 
\email{stephen.mccormick@ltu.se}
\date{\today}

\begin{document}

\begin{abstract}
We construct static vacuum spacetimes with positive cosmological constant that contain any number of non-degenerate black holes inside a cosmological horizon. In particular, we show that static black hole uniqueness fails in the case of a positive cosmological constant. In de~Sitter space, any number of small black holes with arbitrary mass ratios can be placed on a line through the centre of the static patch, with their mutual attraction balanced by the cosmological expansion. The black holes are of small mass since the argument is a gluing construction, and it relies on the infinitesimal rigidity of Schwarzschild--de~Sitter among axially symmetric static deformations with fixed surface gravities. Using the same construction, we also obtain static solutions with one large black hole and many small ones, by gluing small black holes into a sub-extremal Schwarzschild--de~Sitter solution.
\end{abstract}

\maketitle


\section{Introduction}\label{sec-intro}

A static vacuum spacetime with cosmological constant $\Lambda$ is a Lorentzian manifold $(\R\times\mathcal M,\bar g)$, with $\bar g=-V^2\dd t^2+g$, satisfying the Einstein equations $\Ric(\bar g)=\Lambda\bar g$, where $(\mathcal M,g)$ is a Riemannian $3$-manifold and $V$ is a function on $\mathcal M$, which is taken to be positive on the interior of $\mathcal M$ but may vanish on the boundary $\partial\mathcal M$. It is well known that the Einstein equations are equivalent to the static equations
\begin{equation}\label{eq-static}
  V\,\Ric_g=\nabla^2V+\Lambda V g,\qquad \Delta V=-\Lambda V,
\end{equation}
for the static potential $V$. Black hole and cosmological horizons correspond to boundary components of $\mathcal M$ on which $V$ vanishes.

In the case $\Lambda=0$, the uniqueness of static black holes is a classic result in mathematical general relativity. Well known results of Israel \cite{Israel}, and Bunting and Masood-ul-Alam \cite{BM} prove that the only asymptotically flat static vacuum black holes are the Schwarzschild solutions. When $\Lambda<0$, static uniqueness is not fully resolved but there are several partial results suggesting it is similar to the asymptotically flat situation \cite{BGH,Qing,WangAdS,CS,LeeNeves,CGP} (provided that the conformal boundary is fixed).

In the $\Lambda>0$ case, the natural candidate for a black hole uniqueness statement is the Schwarzschild--de~Sitter solution
\begin{equation}\label{eq-SdS}
  g=\frac{\dd r^2}{f(r)}+r^2\,\dd\Omega^2,\qquad
  f(r)=1-\frac{2M}{r}-\frac{\Lambda r^2}{3},
\end{equation}
where $M\in(0,1/(3\sqrt\Lambda))$ is the mass parameter. The function $f$ has two zeroes, $r_b$ and $r_c$ corresponding to the black hole and cosmological horizon respectively, and the solution is defined for $r_b\leq r\leq r_c$. If $M$ is taken to be zero then this is initial data for de~Sitter space, which is simply half of a $3$-sphere and $f$ has only one zero at the equator, corresponding to the cosmological horizon. In either case, the static potential is given by $V=\sqrt{f(r)}$. Under some additional assumptions on the static potential, static uniqueness has been proven for this family of metrics \cite{LR,BCM}, and a proof in the general case has been claimed \cite{MY} (however it is now understood to be incorrect). On the other hand, recently Dias, Gibbons, Santos and Way \cite{DGSW} (see also \cite{DSW}) found numerical solutions corresponding to static binaries of two black holes, indicating that static uniqueness should in fact fail in this setting. The heuristic reason that static uniqueness should fail is straightforward. Essentially, one imagines balancing the gravitational attraction between black holes with the cosmological expansion pulling them apart, and we use the same heuristic to choose the positions of the small black holes in our construction (Section~\ref{ss-NH}).

In this article, we rigorously prove that such static multiple black hole systems exist. The proof is a gluing construction, which is outlined in Section~\ref{ss-strategy}. We place small Schwarzschild black holes at points of an axis of rotational symmetry and correct the resulting approximate solution to an exact one. This is possible up to one obstruction for each black hole, coming from translating it along the axis. The main computation of the article (Proposition~\ref{prop-balance}) shows that this obstruction is, up to a fixed factor and a smaller error, the Newtonian force on the corresponding point mass, and Brouwer's fixed point theorem gives positions at which all of the obstructions vanish.

Throughout, we set $\Lambda=3$ since the general case follows by scaling. Our first main result is the following.
\begin{mainthm}\label{thm-dS}
For any $N\in\mathbb N$ and $\mu_1,\dots,\mu_N>0$, and for all sufficiently small $m>0$, there is a regular static initial data set whose boundary consists of $N+1$ spheres. Of these, $N$ are strictly stable, with surface gravities $1/(4\mu_am)$ for $a=1,\dots,N$, and one is unstable, with surface gravity equal to $1$.
\end{mainthm}
Here, by a regular static initial data set, we mean a compact $3$-manifold $(\mathcal M,g)$ with boundary, and a static potential $V$ satisfying \eqref{eq-static} and:
\begin{itemize}
    \item $V>0$ on the interior of $\mathcal M$,
    \item $V\equiv 0$ on $\partial \mathcal M$, and
    \item the spacetime $-V^2\dd t^2+g$ extends smoothly across each component of $\partial\mathcal M$ as a non-degenerate bifurcate Killing horizon (Definition~\ref{def-regular}).
\end{itemize}
We refer to the components of $\partial\mathcal M$ as horizons. They are minimal surfaces, and their stability refers to their stability as minimal surfaces. The surface gravity of a horizon is the value of $|\nabla V|$ on it, which is constant (Section~\ref{ss-problem}).

These initial data sets can be viewed as small perturbations to de~Sitter space, where $N$ small stable horizons are glued in along a central axis near $r=0$ and the unstable horizon is a perturbation of the unstable horizon in de~Sitter space. The case $N=1$ is uninteresting, as the Schwarzschild--de~Sitter solutions already have these properties, but we remark that in the case $N>1$ the mass ratio between the stable horizons can be chosen arbitrarily, since after rescaling by $m^{-2}$ the metric near the $a$-th stable horizon is close to the Schwarzschild metric of mass $\mu_a$. Furthermore, for $N\geq3$ and distinct $\mu_a$, the solutions are not determined by their surface gravities, since reordering the small black holes along the axis gives non-isometric solutions with the same surface gravities (Proposition~\ref{prop-orderings}).

The same construction glues small black holes into Schwarzschild--de~Sitter, along a radial line and close to the sphere $r=M^{1/3}$, which is where the static potential is maximal.

\begin{mainthm}\label{thm-SdS}
For $0<M<3^{-3/2}$, $N\in\mathbb N$ and $\mu_1,\dots,\mu_N>0$, and for all sufficiently small $m>0$, there is a regular static initial data set whose boundary consists of $N+2$ spheres, of which $N+1$ are strictly stable and one is unstable. Furthermore, the unstable horizon and one stable horizon are close to the cosmological and black hole horizons of a mass $M$ Schwarzschild--de~Sitter solution, and have the same surface gravities. The constants $\mu_a$ determine the surface gravity of the other stable horizons, which are given by $(1-3M^{2/3})^{1/2}/(4\mu_am)$ for $a=1,\dots,N$.
\end{mainthm}

Note that these results contradict the uniqueness claimed in \cite{MY}. We furthermore remark that the solutions of Theorem~\ref{thm-SdS} do not satisfy the hypotheses of the uniqueness theorems of \cite{LR,BCM}, as the maximum of $V$ is not attained on a surface separating the horizons (see Proposition~\ref{prop-maxV}). We also remark that it appears the ideas considered here can be used to construct much more general static solutions, however we do not pursue this analysis further here (see Remark~\ref{rem-general}).

The linear analysis rests on the infinitesimal rigidity of the backgrounds, which may be of independent interest. Varying the mass and rescaling $V$ give static deformations of Schwarzschild--de~Sitter, but no combination of them preserves the surface gravities of both horizons. We show that these are the only axially symmetric solutions of the linearised static equations, so that every such solution preserving both surface gravities must come from a diffeomorphism (Theorem~\ref{thm-sdsnondeg}). For de~Sitter space this is already known to follow from the rigidity of the round $4$-sphere \cite{Besse}.

Hintz \cite{HintzdS} constructs spacetimes with $\Lambda>0$ containing several black holes, by gluing Schwarzschild--de~Sitter and Kerr--de~Sitter black holes into de~Sitter space near points of its future conformal boundary, but these are not static. In other work, he also glues small black holes into initial data sets \cite{HintzID} and along timelike geodesics \cite{HintzI,HintzII,HintzIII}.

While preparing this article, several closely related results were posted to the arXiv. Ozuch \cite{Ozuch}, Li and Sun \cite{LiSun}, Broder and Lafuente \cite{BroderLafuente}, and Chu and Stern \cite{ChuStern} all construct smooth Einstein metrics with positive scalar curvature on connected sums of $S^2\times S^2$. Ozuch observes that his metrics on the connected sum of $k$ copies of $S^2\times S^2$ are of the form $V^2\dd\tau^2+g$ for regular static initial data sets with $k+1$ horizons, all with the same surface gravity (Proposition~6.4 of \cite{Ozuch}). The solutions we construct here are of a different kind, since one of their horizons is unstable and their surface gravities are not all equal (equal surface gravities are required for the Einstein metric to be smooth when the circles are collapsed over horizons). The most closely related work though is that of LeFloch and Rozoy who use similar techniques to glue two small black holes into de Sitter space \cite{LR26a}, and two equal mass black holes in Schwarzschild--de Sitter space \cite{LR26b}. In contrast, we allow for any number of small black holes with different mass ratios to be glued into either de Sitter or Schwarzschild--de Sitter space. The main results of this article were found with the help of AI tools in September 2026, independent of these closely related works, and the main work since then has been in developing the exposition.

The outline of this article is as follows. Section~\ref{sec-setup} states the problem and outlines the strategy, Section~\ref{sec-gauge} sets up the gauge-fixed equations and function spaces, and Section~\ref{sec-sds} proves the rigidity of the backgrounds. Section~\ref{sec-clusters} contains the construction and the proof of Theorem~\ref{thm-props}, which implies Theorems~\ref{thm-dS} and~\ref{thm-SdS}, and shows that the hypotheses of the uniqueness theorems of \cite{LR,BCM} fail for the solutions of Theorem~\ref{thm-SdS}. The standard elliptic estimates we need are collected in Appendix~\ref{app-analysis}, the error bounds in the balancing formula are in Appendix~\ref{app-force}, and Appendix~\ref{app-modes} contains the linearised equations in the mode decomposition.

\addtocontents{toc}{\protect\setcounter{tocdepth}{0}}
\section*{Acknowledgements}
The author is supported by the Olle Engkvist Foundation (239-0644), the Magnus Bergvall Foundation, and foundations managed by the Royal Swedish Academy of Sciences.

\section*{AI disclosure}
This work was completed with extensive use of various AI models from both OpenAI and Anthropic. After several unsuccessful attempts to construct static binary solutions with various models from both companies, the successful strategy employed here was found by Claude Fable 5.1. The writing of the article itself also made significant use of AI tools. Specifically, the writing was carried out in VS Code using Claude Code (with Opus 5 then later Opus 5.5) to draft large parts of the text, with the author editing and revising within the VS Code environment.

\addtocontents{toc}{\protect\setcounter{tocdepth}{1}}

%

\section{Setup and overview}\label{sec-setup}

We aim to construct a compact $3$-manifold $\mathcal M$ with boundary, equipped with a Riemannian metric $g$ and a function $V$ on $\mathcal M$ such that
\begin{equation}\label{eq-problem}
\begin{gathered}
  V\Ric_g=\nabla^2V+3Vg,\qquad \Delta V=-3V,\\
  V>0\ \text{ in }\mathcal M\setminus\partial\mathcal M,\qquad V=0\ \text{ on }\partial\mathcal M,
\end{gathered}
\end{equation}
together with a regularity condition at $\partial\mathcal M$, which we explain below.

\subsection{Horizons}\label{ss-problem} Throughout we will use $H$ to denote a connected component of $\partial\mathcal M$, which we refer to as a horizon. It is well known that $H$ is totally geodesic, and that $|\nabla V|$ is a positive constant on $H$. This constant, $\kappa_H=|\nabla V|>0$, is called the \emph{surface gravity} of $H$.

In a neighbourhood of $H$, we write the metric as
\begin{equation}\label{eq-collar}
  g=\dd s^2+g_H(s),\qquad 0\leq s<s_0,
\end{equation}
for some family of metrics $g_H(s)$ on $H$.

We only consider non-degenerate horizons here, meaning that the spacetime $-V^2\dd t^2+g$ extends across each $H$ as a bifurcate Killing horizon with surface gravity $\kappa_H>0$. We use this condition in its Riemannian form \cite{Chrusciel05,ACD}, in terms of the Riemannian signature spacetime metric
\begin{equation}\label{eq-fg}
  \fg=V^2\,\dd\tau^2+g
\end{equation}
 on $(\mathcal M\setminus\partial\mathcal M)\times\R$. Near $H$ we can write $\fg=\dd s^2+V^2\dd\tau^2+g_H(s)$ with $V^2\dd\tau^2=\kappa_H^2s^2\dd\tau^2+O(s^3)$, since $V=\kappa_Hs+O(s^2)$ by Taylor expansion. If $\tau$ is periodic with period $2\pi/\kappa_H$, then $(s,\kappa_H\tau)$ are standard polar coordinates to leading order, so $\fg$ is Lipschitz with cone angle $2\pi$ at the centre of the polar coordinates, while any other period gives a conical singularity. A non-degenerate horizon is one where $\fg$ is in fact smooth here.

\begin{definition}\label{def-regular} Let $V$ be a function on $\mathcal M$ that is positive on $\mathcal M\setminus\partial\mathcal M$ and vanishes on $\partial\mathcal M$, and let $\kappa_H>0$ be given for each component $H$ of $\partial\mathcal M$. We say that $(g,V)$ \emph{has non-degenerate horizons with surface gravities $\kappa_H$}, if near each $H$ the metric \eqref{eq-fg}, with $\tau$ of period $2\pi/\kappa_H$, extends to a smooth metric across $H$. We say a \emph{regular static initial data set} is a solution of \eqref{eq-problem} whose horizons are non-degenerate with their own surface gravities.
\end{definition}

In terms of the data on $\mathcal M$, this condition says that $g_H(s)$ and $V$ extend smoothly to $-s_0<s<s_0$, with $g_H(s)$ even and $V$ odd in $s$, and $\partial_sV=\kappa_H$ on $H$. That is, $(g,V)$ extends to the double of $\mathcal M$ along $H$, with $V$ changing sign under the reflection.

\subsection{The Riemannian signature spacetime}\label{ss-lift} The coefficient $V$ of $\Ric_g$ in \eqref{eq-problem} vanishes on $\partial\mathcal M$, so the equations degenerate there and standard elliptic theory does not apply up to the boundary. We therefore work with the Riemannian signature spacetime metric $\fg$ given by \eqref{eq-fg}, recalling that \eqref{eq-problem} is equivalent to
\begin{equation}\label{eq-Einstein}
  \Ric(\fg)=3\fg.
\end{equation}
The metric $\fg$ is invariant under the translations of $\tau$ and under $\tau\mapsto-\tau$. Near $H$, with $\tau$ of period $2\pi/\kappa_H$, the horizon is a surface in the interior of a smooth $4$-manifold and \eqref{eq-Einstein} holds up to it, so once a gauge is fixed the interior elliptic theory gives estimates up to $H$.

\begin{figure}[ht]
\centering
\begin{tikzpicture}[scale=0.9]
\begin{scope}
  \draw[thick] plot[smooth,samples=80,domain=0:4] (\x,{0.8*sqrt(\x)*(4-\x)/2});
  \draw[thick] plot[smooth,samples=80,domain=0:4] (\x,{-0.8*sqrt(\x)*(4-\x)/2});
  \fill (0,0) circle (1.4pt); \fill (4,0) circle (1.4pt);
  \node[left] at (0,0) {$H_b$}; \node[right] at (4,0) {$H_c$};
  \draw[thick] (1.6,0) ellipse (0.22 and {0.8*sqrt(1.6)*(4-1.6)/2});
  \node[above] at (1.6,1.3) {\small circle of length $2\pi V/\kappa_b$};
  \node[below] at (-0.1,-1.2) {\small smooth};
  \node[below] at (4.1,-1.2) {\small cone};
  \node at (2,-2.25) {$\tau$ of period $2\pi/\kappa_b$};
\end{scope}
\begin{scope}[xshift=6.5cm]
  \draw[thick] plot[smooth,samples=80,domain=0:4] (\x,{0.8*sqrt(4-\x)*\x/2});
  \draw[thick] plot[smooth,samples=80,domain=0:4] (\x,{-0.8*sqrt(4-\x)*\x/2});
  \fill (0,0) circle (1.4pt); \fill (4,0) circle (1.4pt);
  \node[left] at (0,0) {$H_b$}; \node[right] at (4,0) {$H_c$};
  \draw[thick] (2.4,0) ellipse (0.22 and {0.8*sqrt(4-2.4)*2.4/2});
  \node[above] at (2.4,1.3) {\small circle of length $2\pi V/\kappa_c$};
  \node[below] at (-0.1,-1.2) {\small cone};
  \node[below] at (4.1,-1.2) {\small smooth};
  \node at (2,-2.25) {$\tau$ of period $2\pi/\kappa_c$};
\end{scope}
\end{tikzpicture}
\caption{The $(r,\tau)$ factor of $\fg$ for Schwarzschild--de~Sitter, for the two choices of period. The horizons $H_b$ and $H_c$ are the fixed points of the rotations of $\tau$.}\label{fig-euclid}
\end{figure}
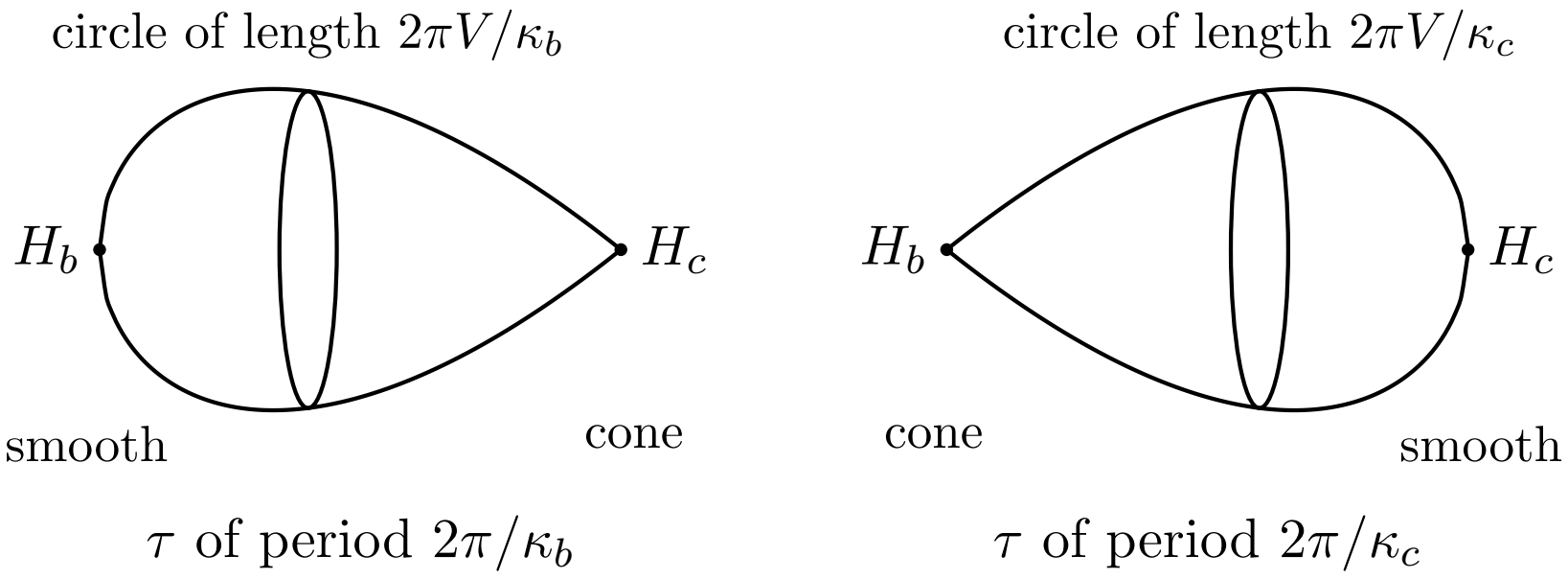

Different components of $\partial\mathcal M$ in general have different surface gravities, so a choice of period for $\tau$ leaves a cone singularity at some of the horizons (Figure~\ref{fig-euclid}), and these cannot in general be removed at all horizons simultaneously (cf. Section~1 of \cite{Anderson2000}). However, we only make use of this construction locally near a fixed horizon, and otherwise we consider $\fg$ on the noncompact manifold $(\mathcal M\setminus\partial\mathcal M)\times\R$.

Although we can't extend the metric smoothly to all boundary components simultaneously in general, it is nevertheless convenient to have one manifold on which all the horizons are interior surfaces. Let $X$ be the closed $4$-manifold obtained from $\mathcal M\times S^1$ by collapsing the circle over each point of $\partial\mathcal M$. For de~Sitter space $X=S^4$, and for Schwarzschild--de~Sitter $X=S^2\times S^2$. Near each $H$, with $\tau$ of period $2\pi/\kappa_H$, the metric $\fg$ is a smooth metric on $X$ across $H$, while over $\mathcal M\setminus\partial\mathcal M$ the manifold $X$ is simply the product. The circle acts on $X$ with fixed point set $\partial\mathcal M$, and the reflection of the circle also acts on $X$.

\subsection{Outline of the construction}\label{ss-strategy} Let $(\mathcal M_0,g_0,V_0)$ be either the de~Sitter static patch or the Schwarzschild--de~Sitter solution of mass $M\in(0,3^{-3/2})$. In both cases $g_0$ and $V_0=f^{1/2}$ are given by \eqref{eq-SdS} with $\Lambda=3$. That is, $\mathcal M_0$ is the closed hemisphere $\{0\leq r\leq1\}$ of the unit $3$-sphere for de~Sitter space, and $\mathcal M_0=[r_b,r_c]\times S^2$ for Schwarzschild--de~Sitter.

By a slight abuse of terminology we will call a function or tensor axially symmetric if it is invariant under the action of $O(2)$, rotating the $2$-sphere about a fixed axis or reflecting through a plane crossing the axis. Writing $\dd\Omega^2=\dd\vartheta^2+\sin^2\vartheta\,\dd\phi^2$ in \eqref{eq-SdS}, with the poles at $\vartheta\in\{0,\pi\}$, this means that the components of the tensor are independent of the angle $\phi$ about the axis, and the components that change sign under $\phi\mapsto-\phi$, such as $\dd r\,\dd\phi$ and $\dd\vartheta\,\dd\phi$, vanish. The \emph{axis} $\{\vartheta=0\}\cup\{\vartheta=\pi\}$ is the set of points fixed by the rotations. It is a union of geodesics joining points of $\partial\mathcal M_0$, and the small black holes are placed on it, near a point $p_*$ at which $\nabla V_0=0$. For de~Sitter space $p_*$ is the centre $r=0$, and for Schwarzschild--de~Sitter it is the point of the axis $\{\vartheta=0\}$ on the sphere $r=M^{1/3}$. All of the metrics we construct live on $\mathcal M_0$ with small $O(2)$-invariant balls centred on the axis removed, and they are axially symmetric.

\begin{figure}[ht]
\centering
\begin{tikzpicture}[scale=0.90]
\begin{scope}
  \draw[thick] (0,0) circle (2.3);
  \node at (0,2.65) {\small cosmological horizon};
  \draw[dashed] (-2.3,0) -- (2.3,0);
  \node[above] at (-1.6,0.02) {\small axis};
  \fill (0,0) circle (1.2pt); \node[below] at (0,-0.07) {$p_*$};
  \foreach \x/\r in {-0.75/0.14,-0.15/0.09,0.55/0.17}{
    \draw[thick] (\x,0) circle (\r); \fill[black!8] (\x,0) circle (\r);}
  \node at (-0.75,0.42) {\small $q_3$}; \node at (-0.15,0.33) {\small $q_2$}; \node at (0.55,0.45) {\small $q_1$};
  \node at (0,-2.75) {\small de Sitter space};
\end{scope}
\begin{scope}[xshift=6.6cm]
  \draw[thick] (0,0) circle (2.3);
  \draw[thick] (0,0) circle (0.7);
  \fill[black!8] (0,0) circle (0.7);
  \draw[dotted,thick] (0,0) ++(25:1.5) arc (25:335:1.5);
  \node at (0,2.65) {\small cosmological horizon $r=r_c$};
  \node at (0,-0.0) {\small $r=r_b$};
  \node at (-0.2,1.9) {\small $r=M^{1/3}$};
  \draw[dashed] (-2.3,0) -- (-0.7,0); \draw[dashed] (0.7,0) -- (2.3,0);
  \fill (1.5,0) circle (1.2pt); \node[below] at (1.5,-0.1) {$p_*$};
  \foreach \x/\r in {1.22/0.08,1.78/0.11}{
    \draw[thick] (\x,0) circle (\r); \fill[black!8] (\x,0) circle (\r);}
  \node at (1.22,0.3) {\small $q_2$}; \node at (1.78,0.33) {\small $q_1$};
  \node at (0,-2.75) {\small Schwarzschild--de Sitter};
\end{scope}
\end{tikzpicture}
\caption{The static slice $\mathcal M_0$ with the small black holes placed on the axis near the critical point $p_*$ of $V_0$.}\label{fig-config}
\end{figure}
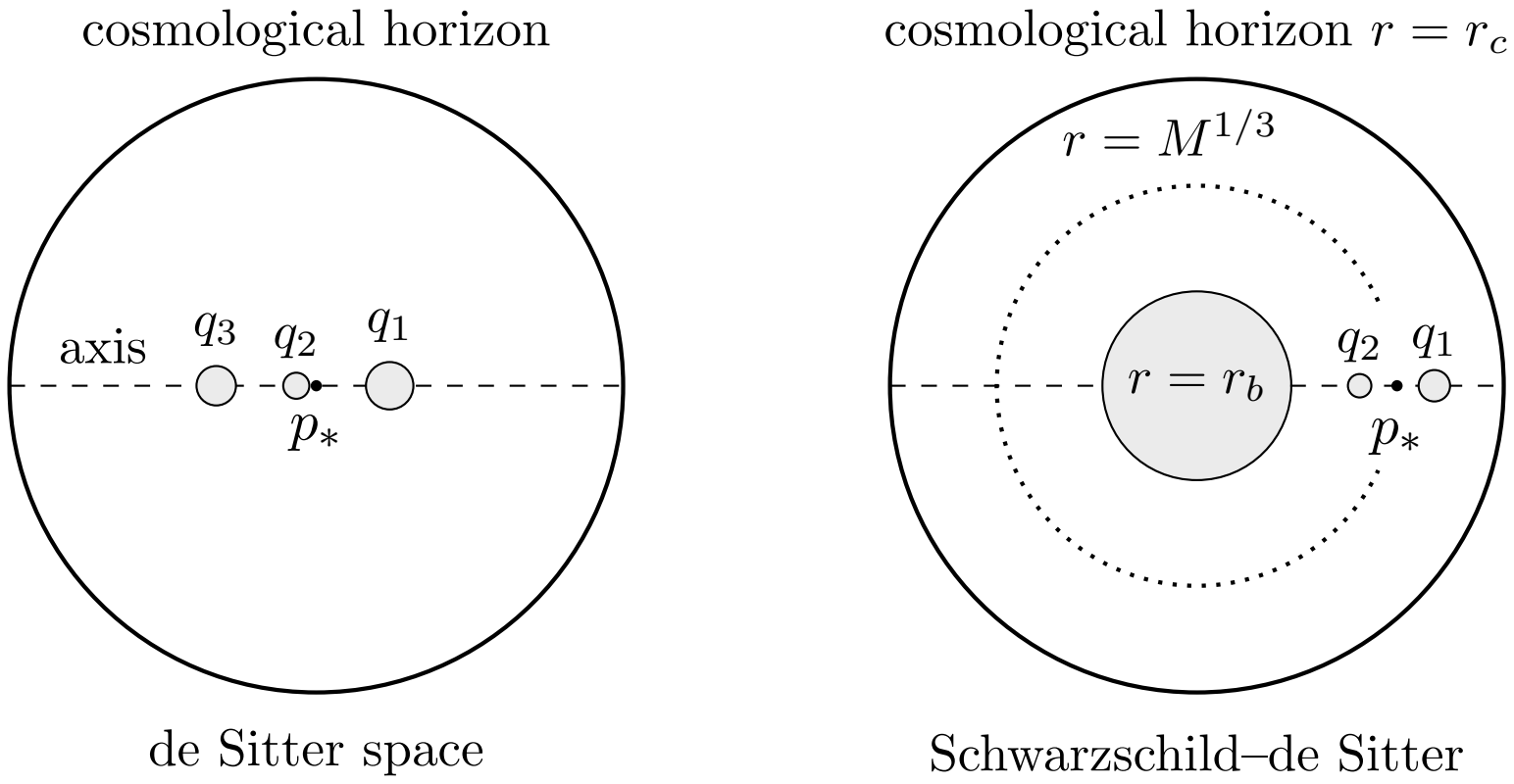

The two parts of the symmetry are used for different purposes. Without symmetry, each small black hole could be translated in three directions, and each translation gives an obstruction to inverting the linearised equations. Invariance under rotations leaves only the obstruction due to translations along the axis, which can be handled by choosing the separation between the black holes carefully. The rotations are generated by the Killing field $\partial_\phi$, which is itself invariant under the rotations and would therefore lie in the kernel of the operator $\xi\mapsto\div(\cL_\xi\fg)$ that we invert to change gauge. We exclude it with the reflection symmetry, since $\partial_\phi$ changes sign under the reflections (Lemma~\ref{lem-killing}).

We give a general overview of the 4 main steps of the construction we develop here.
\begin{enumerate}[(1)]
\item \emph{Gauge fixing} (Section~\ref{sec-gauge}). Since \eqref{eq-Einstein} is invariant under diffeomorphisms, we use DeTurck's trick and add to the Einstein tensor of $\fg$ a Lie derivative term built from the divergence of $\fg$ with respect to a reference metric $\tilde\fg$. This gives an operator $\cN$ with elliptic linearisation, and we show that solutions of $\cN(\fg)=0$ close to $\tilde\fg$ with non-degenerate horizons satisfy \eqref{eq-Einstein}.
\item \emph{Approximate solutions} (Section~\ref{sec-approx}). For points $q_1,\dots,q_N$ along the axis near $p_*$, we remove a small ball around each $q_a$ from $\mathcal M_0$, and near $q_a$ we replace $\fg_0$ by a Euclidean Schwarzschild metric of mass close to $\mu_am$, interpolating between the two on an annulus around $q_a$. Here the $\mu_a>0$ are fixed and $m>0$ is small.
\item \emph{Linear theory} (Sections~\ref{sec-sds}, \ref{ss-models} and~\ref{sec-linear}). We look for a solution of the form $\fg=\tilde\fg+u$ and write $\cN(\tilde\fg+u)=\cN(\tilde\fg)+L_{\tilde\fg}u+Q(u)$, where $L_{\tilde\fg}$ is the linearisation of $\cN$ at $\tilde\fg$ and $Q(u)$ is quadratic in $u$. To solve for $u$ by a contraction argument we need an inverse of $L_{\tilde\fg}$ with bounds that are uniform as $m\to0$. Away from the small black holes, $L_{\tilde\fg}$ is close to the linearisation at $\fg_0$, which is invertible because the background is infinitesimally rigid (Section~\ref{sec-sds}). Near $q_a$, after rescaling by $m$, it is close to the linearisation at the Euclidean Schwarzschild metric, whose only decaying axially symmetric kernel element is the infinitesimal translation along the axis (Proposition~\ref{prop-schw}). Therefore $L_{\tilde\fg}$ can be inverted uniformly in $m$ only up to the translations of the small black holes.
\item \emph{Balancing} (Sections~\ref{sec-projected} and~\ref{sec-nonlinear}). By a fixed point argument we solve the equation up to a multiple $\lambda_a$ of the translation of each small black hole. By Proposition~\ref{prop-balance} and Lemma~\ref{lem-gamma}, $\lambda_a$ is, up to a factor and a smaller error, the derivative with respect to $z_a$ of the Newtonian potential $\Phi$ of Section~\ref{ss-NH}, where $z_a$ is the position of the $a$-th black hole on the axis. Brouwer's fixed point theorem then gives positions $q_a$ for which all of the $\lambda_a$ vanish, and for these $\tilde\fg+u$ is a solution.
\end{enumerate}

All the metrics we consider have non-degenerate horizons, with the surface gravities of $\fg_0$ at the horizons of $\fg_0$, and with prescribed surface gravities $\kappa_a$ at the small black holes. As mentioned in the introduction, fixing the surface gravities removes the variation of the mass and the scaling of $V$, which makes the linearisation at $\fg_0$ invertible. Since we fix the surface gravity of each small black hole rather than its mass, the function spaces also do not depend on the positions $q_a$, so these can be varied continuously in step~(4).


\section{The gauge-fixed equations}\label{sec-gauge}

In this section we set up the equation that we solve. We fix the gauge with DeTurck's trick, show that the zeros of the resulting operator $\cN$ near the reference metric solve \eqref{eq-Einstein} (Proposition~\ref{prop-gaugevanish}), and show that the linearisation of $\cN$ at a background is an isomorphism if and only if the background is infinitesimally rigid (Proposition~\ref{prop-kernel}).

\subsection{Function spaces}\label{ss-spaces} All tensors we consider are independent of $\tau$, invariant under $\tau\mapsto-\tau$ and axially symmetric. Invariance under $\tau\mapsto-\tau$ means that a symmetric $2$-tensor $k$ has no $\dd\tau\,\dd x^i$ components, so that $k=k_{\tau\tau}\dd\tau^2+h$ with $h$ a symmetric $2$-tensor on $\mathcal M\setminus\partial\mathcal M$, and that a $1$-form has no $\dd\tau$ component, so that it is a $1$-form on $\mathcal M\setminus\partial\mathcal M$.

Let $(g,V)$ be an axially symmetric pair with non-degenerate horizons, with surface gravities $\kappa_H$, and let $X$ be the closed $4$-manifold of Section~\ref{ss-lift}, so that the metric $\fg=V^2\dd\tau^2+g$, with $\tau$ of period $2\pi/\kappa_H$, is a smooth metric on $X$ near $H$. For an integer $j\geq0$ and $\alpha\in(0,1)$ we let $C^{j,\alpha}(X)$ be the space of symmetric $2$-tensors $k=k_{\tau\tau}\dd\tau^2+h$, with $k_{\tau\tau}$ and $h$ of class $C^{j,\alpha}$ on $\mathcal M\setminus\partial\mathcal M$, such that near each $H$, with $\tau$ of period $2\pi/\kappa_H$, the tensor $k$ extends to a $C^{j,\alpha}$ tensor on $X$. We define $C^{j,\alpha}(X)$ for functions and $1$-forms in the same way.

\begin{lemma}\label{lem-parity} Let $H$ be a component of $\partial\mathcal M$, and $s$ be the distance to $H$, so that $g=\dd s^2+g_H(s)$ near $H$, and let $n=\partial_s$ and $x$ be coordinates on $H$. Then $k=k_{\tau\tau}\dd\tau^2+h$ is smooth on $X$ near $H$ if and only if the tensor $h$ and the function $k_{\tau\tau}/V^2$ extend smoothly to $-s_0<s<s_0$, with $h$ and $k_{\tau\tau}/V^2$ invariant under $(s,x)\mapsto(-s,x)$, and
\begin{equation}\label{eq-kappalin}
  k_{\tau\tau}/V^2=h(n,n)\qquad\text{on }H.
\end{equation}
Similarly, a function or a $1$-form is smooth on $X$ near $H$ if and only if it extends smoothly to $-s_0<s<s_0$ and is invariant under $(s,x)\mapsto(-s,x)$.
\end{lemma}

\begin{proof}
Let $\theta=\kappa_H\tau$, so that $(s,\theta)$ are standard polar coordinates on $X$ near $H$ and $\fg=\dd s^2+(V/\kappa_H)^2\dd\theta^2+g_H(s)$. Writing $\dd s$ and $s\,\dd\theta$ in Cartesian coordinates, one sees that a tensor $a\,\dd s^2+b\,\dd\theta^2+2c_A\dd s\,\dd x^A+e_{AB}\dd x^A\dd x^B$, with coefficients independent of $\theta$, is smooth if and only if $a$, $b/s^2$ and $e_{AB}$ are even smooth functions of $s$ with $a=b/s^2$ at $s=0$, and the $c_A$ are odd smooth functions of $s$. For $\fg$ it follows that $(V/(\kappa_Hs))^2$ is a smooth even function of $s$, equal to $1$ at $s=0$. For $k$, we have $a=h(n,n)$ and $b/s^2=(k_{\tau\tau}/V^2)(V/(\kappa_Hs))^2$, and the conclusion follows. Functions and $1$-forms are similar.
\end{proof}

For $k\in C^{2,\alpha}(X)$ and a point of $H$, the restriction of $k$ to the plane normal to $H$ in $X$ is invariant under the rotations, so it is a multiple of the metric, and $k$ vanishes on pairs of a vector normal to $H$ and a vector tangent to $H$. As in the proof of Lemma~\ref{lem-parity}, this gives \eqref{eq-kappalin}, and $h(n,v)=0$ on $H$ for $v$ tangent to $H$. If $\fg+k$ is positive definite, then it is a $C^{2,\alpha}$ metric on $X$ near each $H$, and it is the metric associated to the pair $(g',V')=(g+h,(V^2+k_{\tau\tau})^{1/2})$. Note that $V'$ vanishes on $\partial\mathcal M$, and on $H$ we have
\[
  |\nabla V'|_{g'}=\kappa_H\left(\frac{1+k_{\tau\tau}/V^2}{1+h(n,n)}\right)^{1/2}=\kappa_H .
\]
Thus $(g',V')$ has non-degenerate horizons with the same surface gravities $\kappa_H$, except that the extension across each $H$ is of class $C^{2,\alpha}$ instead of smooth. In this sense, perturbations in $C^{2,\alpha}(X)$ preserve the surface gravities.

\subsection{Gauge fixing}\label{ss-gauge} Let $\Ein(\fg)=\Ric(\fg)-\frac12R(\fg)\,\fg$ be the Einstein tensor, so that \eqref{eq-Einstein} is equivalent to $\Ein(\fg)+3\fg=0$. We break diffeomorphism invariance with DeTurck's trick \cite{DeTurck81,DeTurck83}, by adding a Lie derivative term as follows. Let $\tilde\fg=\tilde V^2\dd\tau^2+\tilde g$, where $(\tilde g,\tilde V)$ is an axially symmetric pair with non-degenerate horizons having surface gravities $\kappa_H$, which need not satisfy $\Ric(\tilde\fg)=3\tilde\fg$. Let $C^{j,\alpha}(X)$ be the spaces of Section~\ref{ss-spaces} for $(\tilde g,\tilde V)$. For $\fg=\tilde\fg+k$ with $k\in C^{2,\alpha}(X)$ and $\fg$ positive definite on $X$ we set
\begin{equation}\label{eq-N}
  W(\fg)=\div_{\tilde\fg}(\fg),\qquad
  \cN(\fg)=\Ein(\fg)+3\fg-\frac12\cL_{W(\fg)}\fg,
\end{equation}
that is, $W(\fg)_j=\tilde\fg^{ik}\tilde\nabla_i\fg_{kj}$. Note that $W(\fg)\in C^{1,\alpha}(X)$ and $\cN(\fg)\in C^{0,\alpha}(X)$, and we have $W(\tilde\fg)=0$ and $\cN(\tilde\fg)=\Ein(\tilde\fg)+3\tilde\fg$. We use the Einstein tensor and the divergence, rather than the Ricci tensor and the Bianchi operator as in \cite{GrahamLee,Biquard}, because then the zeros of $\cN$ near $\tilde\fg$ solve $\Ric(\fg)=3\fg$ for every choice of $\tilde\fg$ (Proposition~\ref{prop-gaugevanish}). The gauge condition $\div_{\tilde\fg}(\fg)=0$ is then the slice condition of Ebin \cite{Ebin} (see also Section~12.C of \cite{Besse}).

\begin{lemma}\label{lem-elliptic} The linearisation of $\cN$ at $\fg$ is elliptic if $|\fg-\tilde\fg|_{\tilde\fg}$ is sufficiently small independent of $\tilde\fg$, and at $\fg=\tilde\fg$ its principal symbol is
\[
  \sigma_\xi(k)_{ij}=\frac12|\xi|^2k_{ij}+\frac12\xi_i\xi_j\tr k-\frac12\left(|\xi|^2\tr k-k(\xi,\xi)\right)\fg_{ij} .
\]
\end{lemma}

\begin{proof}
By Theorem~1.174 of \cite{Besse}, the symbol of $\mathrm D\Ric(k)$ is $\frac12\left(|\xi|^2k_{ij}-\xi_ik_{jl}\xi^l-k_{il}\xi^l\xi_j+\xi_i\xi_j\tr k\right)$ and that of $\mathrm DR(k)$ is $|\xi|^2\tr k-k(\xi,\xi)$, while at $\fg=\tilde\fg$ the symbol of $k\mapsto-\frac12\cL_{\div(k)}\fg$ is $\frac12\left(\xi_ik_{jl}\xi^l+k_{il}\xi^l\xi_j\right)$. Let $|\xi|=1$ and $\sigma_\xi(k)=0$. The trace gives $-\tr k+2k(\xi,\xi)=0$, and evaluating on $(\xi,\xi)$ gives $k(\xi,\xi)=0$, and therefore $\tr k=0$ and $\sigma_\xi(k)=\frac12k=0$. Invertibility of the symbol is an open condition, and at each point it depends only on $\fg$ relative to $\tilde\fg$. We can therefore ensure invertibility of the symbol when $|\fg-\tilde\fg|_{\tilde\fg}$ is small, independently of $\tilde\fg$.
\end{proof}

We now show that zeros of $\cN$ solve $\Ric(\fg)=3\fg$. This follows from an integration by parts on $\mathcal M$, which produces no boundary terms on the horizons for the following reason. Since $V\dd\mu_g\,\dd\tau$ is the volume form of $\fg$, the divergence of a $1$-form $\omega$ with respect to $\fg$ is $\div_\fg(\omega)=V^{-1}\div_g(V\omega)$. If $\omega$ is $C^1$ up to $\partial\mathcal M$, the divergence theorem on $\mathcal M$ therefore gives $\int_{\mathcal M}\div_\fg(\omega)\,V\dd\mu_g=0$, as $V$ vanishes on $\partial\mathcal M$. Tensors in $C^1(X)$ are $C^1$ up to $\partial\mathcal M$, and applying this to $\omega=k(Z,\cdot)$ for a symmetric $2$-tensor $k$ and a $1$-form $Z$ in $C^1(X)$ gives
\begin{equation}\label{eq-ibp}
  \int_{\mathcal M}\ip{\div(k)}{Z}\,V\dd\mu_g=-\frac12\int_{\mathcal M}\ip{k}{\cL_Z\fg}\,V\dd\mu_g
\end{equation}
where $\div$, $\cL$ and the inner products are those of $\fg$.

\begin{proposition}\label{prop-gaugevanish} Let $\fg=\tilde\fg+k$ with $k\in C^{2,\alpha}(X)$, and write $\fg=V^2\dd\tau^2+g$. If $\cN(\fg)=0$ and $|k|_{\tilde\fg}$ is sufficiently small, then $\Ric(\fg)=3\fg$, and $(\mathcal M,g,V)$ is a regular static initial data set with the surface gravities of $\tilde\fg$.\end{proposition}

\begin{proof}
By Lemma~\ref{lem-elliptic} and elliptic regularity, $g$ and $V$ are smooth on $\mathcal M\setminus\partial\mathcal M$, and near each $H$ the metric $\fg$ with $\tau$ of period $2\pi/\kappa_H$ is smooth across $H$, so the horizons of $(g,V)$ are non-degenerate, with the surface gravities of $\tilde\fg$. By the contracted Bianchi identity $\div(\Ein(\fg))=0$, and $\div(\fg)=0$, so with $W=W(\fg)$ we get $0=\div(\cN(\fg))=-\frac12\div(\cL_W\fg)$. Multiplying by $W$ and using \eqref{eq-ibp}, we obtain
\[
  0=\int_{\mathcal M}\ip{\div(\cL_W\fg)}{W}\,V\dd\mu_g=-\frac12\int_{\mathcal M}|\cL_W\fg|^2\,V\dd\mu_g .
\]
Hence $\cL_W\fg=0$, and $\Ein(\fg)+3\fg=\cN(\fg)+\frac12\cL_W\fg=0$.
\end{proof}

\subsection{The linearised operator}\label{ss-linearised} Let $(\mathcal M_0,g_0,V_0)$ be one of the backgrounds of Section~\ref{ss-strategy} and $\fg_0=V_0^2\dd\tau^2+g_0$, so that $\Ein(\fg_0)+3\fg_0=0$, and take $\tilde\fg=\fg_0$. In this case $W(\fg_0+k)=\div(k)$, and the linearisation of $\cN$ at $\fg_0$ is
\begin{equation}\label{eq-L}
  Lk=\mathrm D\Ein(k)+3k-\frac12\cL_{\div(k)}\fg_0,
\end{equation}
where $\mathrm D\Ein(k)$ is the derivative of $\Ein$ at $\fg_0$ in the direction $k$, and all operators are taken with respect to $\fg_0$. To write $L$ out we use the Lichnerowicz Laplacian and the Einstein operator,
\[
  (\Delta_Lk)_{ij}=-\Delta k_{ij}+\Ric_i{}^pk_{pj}+\Ric_j{}^pk_{ip}-2R_{ipjq}k^{pq},\qquad (\Delta_Ek)_{ij}=-\Delta k_{ij}-2R_{ipjq}k^{pq},
\]
where $R_{ipjq}$ is the curvature tensor. The first variation of the Ricci tensor is $\mathrm D\Ric(k)=\frac12\Delta_Lk-\frac12\nabla^2\tr k+\frac12\cL_{\div(k)}\fg$ (Theorem~1.174 of \cite{Besse}). At $\fg_0$ we have $\Delta_L=\Delta_E+6$ and $R(\fg_0)=12$, and $\mathrm DR(k)=-\Delta\tr k+\div(\div(k))-3\tr k$, so that
\begin{equation}\label{eq-Lexplicit}
  Lk=\frac12\Delta_Ek-\frac12\nabla^2\tr k+\frac12\left(\Delta\tr k+3\tr k-\div(\div(k))\right)\fg_0 .
\end{equation}

\begin{lemma}\label{lem-selfadjoint} For any reference metric $\tilde\fg$, the linearisation $L_{\tilde\fg}$ of $\cN$ at $\tilde\fg$ differs from its formal adjoint with respect to $\tilde V\dd\mu_{\tilde g}$ by a zeroth order operator whose coefficients are linear in $\Ein(\tilde\fg)+3\tilde\fg$. In particular $L$ is formally self-adjoint, that is,
\[
  \int_{\mathcal M_0}\ip{Lk_1}{k_2}\,V_0\dd\mu_{g_0}=\int_{\mathcal M_0}\ip{k_1}{Lk_2}\,V_0\dd\mu_{g_0}\qquad\text{for all }k_1,k_2\in C^{2,\alpha}(X).
\]
\end{lemma}

\begin{proof}
Consider the functional $\int_{\mathcal M}(R(\fg)-6)\,V\dd\mu_g$, which is the Einstein--Hilbert functional of $\fg$ with the integration over $\tau$ omitted. Its first variation at $\fg$ in the direction $k$ is $-\int_{\mathcal M}\ip{\Ein(\fg)+3\fg}{k}\,V\dd\mu_g$, the boundary terms vanishing as in \eqref{eq-ibp}. Its second variation at $\tilde\fg$ in the directions $k_1$ and $k_2$ is therefore $-\int_{\mathcal M}\ip{\mathrm D\Ein(k_1)+3k_1}{k_2}\,\tilde V\dd\mu_{\tilde g}$ plus terms which are algebraic in $k_1$ and $k_2$ and linear in $\Ein(\tilde\fg)+3\tilde\fg$. The second variation is symmetric in $k_1$ and $k_2$, so $\mathrm D\Ein$ at $\tilde\fg$ differs from its formal adjoint by a zeroth order operator of this kind (compare Section~12.C of \cite{Besse}). The linearisation of the gauge term at $\tilde\fg$ is $k\mapsto-\frac12\cL_{\div(k)}\tilde\fg$, because $W(\tilde\fg)=0$, and by \eqref{eq-ibp} it is formally self-adjoint, with $-\frac12\int\ip{\cL_{\div(k_1)}\tilde\fg}{k_2}\,\tilde V\dd\mu_{\tilde g}=\int\ip{\div(k_1)}{\div(k_2)}\,\tilde V\dd\mu_{\tilde g}$.
\end{proof}

We change gauge with the operator $\xi\mapsto\div(\cL_\xi\fg_0)$. By \eqref{eq-ibp}, if $\xi\in C^2(X)$ and $\div(\cL_\xi\fg_0)=0$, then $\cL_\xi\fg_0=0$. That is, $\cL_\xi g_0=0$ and $\xi(V_0)=0$, since $(\cL_\xi\fg_0)_{\tau\tau}=2V_0\xi(V_0)$. In particular, $\xi$ is a Killing field of $g_0$ that preserves $V_0$. The next lemma shows that any such vector field on $X$ in fact vanishes.

\begin{lemma}\label{lem-killing} If $\xi$ is an axially symmetric vector field on $\mathcal M_0$ with $\cL_\xi g_0=0$ and $\xi(V_0)=0$, then $\xi=0$.
\end{lemma}

\begin{proof}
The function $V_0=f^{1/2}$ depends only on $r$, and $\partial_rV_0\ne0$ on the interior of $\mathcal M_0$ except at the centre for de~Sitter space and on the sphere $r=M^{1/3}$ for Schwarzschild--de~Sitter. Therefore $\xi(V_0)=0$ implies $\xi(r)=0$, first away from these sets and then by continuity, and $\xi$ is tangent to the spheres $\{r=\text{const}\}$. In coordinates $(r,\theta^A)$, with $\dd\Omega^2=\Omega_{AB}\dd\theta^A\dd\theta^B$, we have $\xi=\xi^A\partial_A$, the $(r,A)$ components of $\cL_\xi g_0=0$ are $r^2\Omega_{AB}\partial_r\xi^B=0$, and the $(A,B)$ components say that $\xi$ is a Killing field of $\dd\Omega^2$. Therefore $\xi$ is a single infinitesimal rotation of $S^2$, independent of $r$. The rotations about the axis fix only the multiples of $\partial_\phi$, and the reflections change the sign of $\partial_\phi$, so $\xi=0$.
\end{proof}

\begin{definition}\label{def-rigid}
We say that $\fg_0$ is \emph{infinitesimally rigid} if every $k\in C^{2,\alpha}(X)$ with $\mathrm D\Ein(k)+3k=0$ is of the form $k=\cL_\xi\fg_0$ with $\xi\in C^{3,\alpha}(X)$.
\end{definition}

\begin{proposition}\label{prop-kernel}\leavevmode
\begin{enumerate}[(a)]
\item The operator $\xi\mapsto\div(\cL_\xi\fg_0)$ is an isomorphism from $C^{3,\alpha}(X)$ to $C^{1,\alpha}(X)$.
\item $L:C^{2,\alpha}(X)\to C^{0,\alpha}(X)$ is Fredholm of index zero. If $Lk=0$, then $\div(k)=0$ and $\mathrm D\Ein(k)+3k=0$. The operator $L$ is an isomorphism if and only if $\fg_0$ is infinitesimally rigid.
\end{enumerate}
\end{proposition}

\begin{proof}
Consider (a) first. Commuting derivatives gives $\div(\cL_\xi\fg_0)=\Delta\xi+\nabla\div(\xi)+3\xi$, so the operator is elliptic, and it is formally self-adjoint with respect to $V_0\dd\mu_{g_0}$ by \eqref{eq-ibp}. Furthermore, it is injective by the paragraph before Lemma~\ref{lem-killing} and the lemma itself. Therefore by Lemma~\ref{lem-B1} it is Fredholm of index zero from $C^{2,\alpha}(X)$ to $C^{0,\alpha}(X)$, and hence an isomorphism. By elliptic regularity it is also an isomorphism from $C^{3,\alpha}(X)$ to $C^{1,\alpha}(X)$.

We now consider (b). By Lemmas~\ref{lem-elliptic}, \ref{lem-selfadjoint} and~\ref{lem-B1}, $L$ is Fredholm of index zero. Differentiating the identity $\div_\fg(\Ein(\fg)+3\fg)=0$ at $\fg_0$, where $\Ein(\fg_0)+3\fg_0=0$, gives $\div(\mathrm D\Ein(k)+3k)=0$ for every $k$. Applying $\div$ to $Lk=0$ therefore gives $\div(\cL_{\div(k)}\fg_0)=0$. By elliptic regularity $k$ is smooth, and so $\div(k)=0$ by (a), and we obtain $\mathrm D\Ein(k)+3k=Lk=0$. If $\fg_0$ is infinitesimally rigid and $Lk=0$, then $k=\cL_\xi\fg_0$ with $\xi\in C^{3,\alpha}(X)$, and $\div(\cL_\xi\fg_0)=\div(k)=0$, so $\xi=0$ by (a), and $k=0$. Thus $L$ is injective, and hence an isomorphism. Conversely, let $L$ be an isomorphism and $\mathrm D\Ein(k)+3k=0$, and let $\xi\in C^{3,\alpha}(X)$ be given by (a) with $\div(\cL_\xi\fg_0)=\div(k)$. Then $L(k-\cL_\xi\fg_0)=0$, so $k=\cL_\xi\fg_0$.
\end{proof}


\section{Infinitesimal rigidity of the backgrounds}\label{sec-sds}

In this section, we show that both backgrounds are infinitesimally rigid in the sense of Definition~\ref{def-rigid}.

\subsection{De~Sitter space}\label{ss-dS} Recall that for de~Sitter space, the cosmological horizon is the only horizon and has surface gravity $\kappa=1$. With $\tau$ having period $2\pi$, $\fg_0$ is simply the unit round metric on $X=S^4$. Infinitesimal rigidity for $S^4$ follows from a standard result that can be found, for example, in Chapter~12 of \cite{Besse}.

\begin{proposition}\label{prop-dSnondeg} De~Sitter space is infinitesimally rigid, and $L:C^{2,\alpha}(X)\to C^{0,\alpha}(X)$ is an isomorphism.
\end{proposition}

\begin{proof}
By part (b) of Proposition~\ref{prop-kernel}, it suffices to show that $L$ is injective. To that end, let $Lk=0$ and notice that $\div(k)=0$ by Proposition~\ref{prop-kernel}. Setting $u=\tr k$, the trace of \eqref{eq-Lexplicit} is given by $\Delta u+3u-2\div(\div(k))$, so we have $\Delta u+3u=0$. Note that the eigenvalues of $-\Delta$ on the round $S^4$ are $j(j+3)$, $j\geq0$, so $u=0$, and then $Lk=\frac12\Delta_Ek$ by \eqref{eq-Lexplicit}. On the unit $S^4$ we have $R_{ipjq}k^{pq}=(\tr k)(\fg_0)_{ij}-k_{ij}=-k_{ij}$, so $\Delta_Ek=-\Delta k+2k$, and integrating $\ip{\Delta_Ek}{k}$ over $S^4$ gives $\int|\nabla k|^2+2\int|k|^2=0$ and therefore $k=0$.
\end{proof}

\subsection{Schwarzschild--de~Sitter}\label{ss-sds} 
Recall that for $M\in(0,3^{-3/2})$, the function $f=1-2M/r-r^2$ has two positive zeros $r_b<r_c$, and the Schwarzschild--de~Sitter solution of mass $M$ is given by $(\mathcal M_0=[r_b,r_c]\times S^2,g_0)$ where
\[
  g_0=\frac{\dd r^2}f+r^2\dd\Omega^2,\qquad V_0=f^{1/2},
\]
where $\Omega=\dd\Omega^2$ is the round metric on $S^2$. The horizons at $r=r_b$ and $r=r_c$ have surface gravities $\kappa_b=\frac12|f'(r_b)|$ and $\kappa_c=\frac12|f'(r_c)|$. In this case we don't have a sign for $\Delta_E$ to make use of, but we are able to use a separation of variables argument instead.

\begin{theorem}\label{thm-sdsnondeg} For every $M\in(0,3^{-3/2})$, the Schwarzschild--de~Sitter solution of mass $M$ is infinitesimally rigid and therefore $L:C^{2,\alpha}(X)\to C^{0,\alpha}(X)$ is an isomorphism.
\end{theorem}

Let $Y_\ell=P_\ell(\cos\vartheta)$ be the axially symmetric spherical harmonic of degree $\ell$, where $P_\ell$ is the Legendre polynomial. A tensor $k$ is a sum over $\ell$ of modes of degree $\ell$, and, dropping the subscript $\ell$, each mode can be written as
\begin{equation}\label{eq-mode}
  k_{\tau\tau}=2A\,Y\,V_0^2,\qquad h=B\,Y\,\frac{\dd r^2}f+2I\,\dd r\,\dd Y+r^2\left(J\,Y\,\Omega+G\,\mathrm{Hess}_\Omega Y\right),
\end{equation}
where $A,B,I,J,G$ are functions of $r$, and $\mathrm{Hess}_\Omega Y$ is the Hessian of $Y$ with respect to $\Omega$. This is the decomposition of Regge and Wheeler \cite{RW,Zerilli} into even-parity (polar) perturbations. The odd-parity perturbations, which are built from the rotated gradient of $Y$, change sign under the reflections and so do not occur. Since $\mathrm{Hess}_\Omega Y=-Y\,\Omega$ for $\ell=1$ and $Y$ is constant for $\ell=0$, we set $G=0$ for $\ell\leq1$ and $I=0$ for $\ell=0$.

\begin{lemma}\label{lem-moderegular} A single mode of the form \eqref{eq-mode} is $C^\infty(X)$ if and only if $A,B,I,J,G$ are smooth on $[r_b,r_c]$ and
\begin{equation}\label{eq-fixedkappa}
  2 A(r_b)=B(r_b),\quad \text{ and } \quad 2 A(r_c)=B(r_c).
\end{equation}
In particular, each mode of a $C^\infty(X)$ tensor is also $C^\infty(X)$, and satisfies \eqref{eq-fixedkappa}.
\end{lemma}

\begin{proof}
By Lemma~\ref{lem-parity}, a tensor $k=k_{\tau\tau}\dd\tau^2+h$ is smooth on $X$ near the horizon $\{r=r_j\}$, where $r_j$ is $r_b$ or $r_c$, if and only if $h$ and $k_{\tau\tau}/V_0^2$ are smooth and even in the distance $s$ to the horizon, and $k_{\tau\tau}/V_0^2=h(n,n)$ on the horizon, where $n=\partial_s$. Since the horizon is non-degenerate, $V_0$ is a smooth odd function of $s$ with $\partial_sV_0=\kappa_j\ne0$ at $s=0$ (see the paragraph after Definition~\ref{def-regular}), and $\dd r/\dd s=\pm V_0$, with $+$ at $r_b$ and $-$ at $r_c$. Therefore $r$ is a smooth even function of $s$, and hence so is every smooth function of $r$. Conversely, if $F$ is a smooth even function of $s$, then $\partial_sF$ and $V_0$ are odd and $V_0$ has a simple zero at $s=0$, so $\dd F/\dd r=\pm\partial_sF/V_0$ is again a smooth even function of $s$. Repeating this, we see that every derivative of $F$ with respect to $r$ extends continuously to $r_j$, so $F$ is smooth in $r$. For the mode \eqref{eq-mode} we have $k_{\tau\tau}/V_0^2=2AY$, $h(n,n)=BY$ and $h(n,\partial_\vartheta)=\pm V_0\,I\,Y'$, where $V_0$ is odd in $s$, and the components of $h$ tangent to the spheres are given by $r^2J$ and $r^2G$. Hence the mode lies in $C^\infty(X)$ if and only if $A,B,I,J,G$ are smooth in $r$ and $2A(r_j)=B(r_j)$.

Now note that near each horizon $X$ is the product of a disc and $S^2$, and on each sphere, the projection onto a degree is the $L^2$-orthogonal projection onto a finite-dimensional space of tensors on $S^2$, invariant under $O(3)$. In particular, it preserves both smoothness on $X$ and axial symmetry.
\end{proof}

Similarly, an axially symmetric $1$-form on $\mathcal M_0$ is a sum over $\ell$ of $1$-forms of degree $\ell$, which have the form $\xi=a(r)Y\dd r+b(r)\dd Y$. By Lemma~\ref{lem-parity} it lies in $C^\infty(X)$ if and only if $a$ and $b$ are smooth on $[r_b,r_c]$, since $\xi(n)=\pm f^{1/2}aY$. The change of gauge $k\mapsto k+\cL_\xi\fg_0$ adds $\cL_\xi g_0$ to $h$ and $\xi(V_0^2)$ to $k_{\tau\tau}$, and with the Christoffel symbols of $\fg_0$ listed in Appendix~\ref{app-modes} one finds that it changes the mode functions by
\begin{equation}\label{eq-gauge}
\begin{gathered}
  A\mapsto A+\frac12f'a,\qquad B\mapsto B+2fa'+f'a,\qquad I\mapsto I+a+b'-\frac{2b}{r},\\
  J\mapsto J+\frac{2f}{r}a,\qquad G\mapsto G+\frac{2b}{r^2}.
\end{gathered}
\end{equation}
For $\ell=1$ the change of $G$ is absorbed into $J$, which becomes $J\mapsto J+\frac{2f}{r}a-\frac{2b}{r^2}$.

The equations $\mathrm D\Ein(k)+3k=0$ decouple into degrees. For a mode \eqref{eq-mode} the components of $\mathrm D\Ein(k)+3k$ are given by \eqref{eq-Mtt}--\eqref{eq-MQ} in Appendix~\ref{app-modes}, and we call the vanishing of these components the $(\tau\tau)$, $(rr)$, $(r\vartheta)$, angular trace and trace-free angular equations.

\begin{lemma}\label{lem-RW} For $\ell\geq2$, every mode $k_\ell$ of degree $\ell$ is of the form $k_\ell=\cL_\xi\fg_0+\bar k$, where the mode functions of $\bar k$ satisfy $\bar I=\bar G=0$, and $\xi$ is given by
\[
  b=\frac12 r^2G,\qquad a=I-b'+\frac{2}{r}b .
\]
In particular $\xi\in C^\infty(X)$ if $k_\ell\in C^\infty(X)$. If $\mathrm D\Ein(\bar k)+3\bar k=0$, then $\bar B=-2\bar A$,
\begin{equation}\label{eq-Dreconstruct}
  \bar J=\frac{r^2f'\bar B'+\left(\ell(\ell+1)-2f+r^2(f')^2/f\right)\bar B}{\ell(\ell+1)-2}\qquad\text{on }(r_b,r_c),
\end{equation}
and
\begin{equation}\label{eq-Hode}
  \frac f{r^2}\left(r^2f\bar B'\right)'+\mathcal V_\ell\bar B=0,\qquad
  \mathcal V_\ell=-\left(\frac{\ell(\ell+1)}{r^2}+6\right)f-(f')^2 .
\end{equation}
\end{lemma}

\begin{proof}
The formula for $\xi$ follows from \eqref{eq-gauge}. With $\bar I=\bar G=0$, the trace-free angular equation \eqref{eq-MQ} is $\bar B+2\bar A=0$, and the $(r\vartheta)$ equation \eqref{eq-Mrth} then gives $\bar J'=\bar B'+\frac{f'}{f}\bar B$, which we use to eliminate $\bar J'$ and $\bar J''$ from the remaining equations. The angular trace equation \eqref{eq-MP} then holds identically, as it must by the linearised Bianchi identity. The $(rr)$ equation \eqref{eq-Mrr} contains no second derivatives, and it contains $\bar J$ undifferentiated, with coefficient $-(\ell(\ell+1)-2)/(2r^2)\ne0$. Solving it for $\bar J$, we obtain \eqref{eq-Dreconstruct}, and substituting this into the $(\tau\tau)$ equation \eqref{eq-Mtt} gives \eqref{eq-Hode}.
\end{proof}

\begin{proposition}\label{prop-lge2} Let $\ell\geq2$, and let $k_\ell\in C^\infty(X)$ be of degree $\ell$ with $\mathrm D\Ein(k_\ell)+3k_\ell=0$. Then $k_\ell=\cL_\xi\fg_0$ with $\xi\in C^\infty(X)$.
\end{proposition}

\begin{proof}
Let $\xi$ and $\bar k=k_\ell-\cL_\xi\fg_0$ be as in Lemma~\ref{lem-RW}. Then $\xi\in C^\infty(X)$, so $\bar k\in C^\infty(X)$ and $\mathrm D\Ein(\bar k)+3\bar k=0$, and it suffices to show that $\bar k=0$. By Lemma~\ref{lem-moderegular} the mode functions of $\bar k$ are smooth on $[r_b,r_c]$ with $\bar A(r_j)=\frac12\bar B(r_j)$, and as $\bar B=-2\bar A$, this gives $\bar B(r_b)=\bar B(r_c)=0$. On $(r_b,r_c)$ we have $f>0$, and hence $\mathcal V_\ell<0$. If $\bar B\not\equiv0$, it has an interior extremum $r_0$ with $\bar B(r_0)\ne0$, $\bar B'(r_0)=0$ and $\bar B(r_0)\bar B''(r_0)\leq0$, and \eqref{eq-Hode} gives $\mathcal V_\ell(r_0)\bar B(r_0)^2=-f^2\bar B\bar B''(r_0)\geq0$, a contradiction. Thus $\bar B\equiv0$, and $\bar A$ and $\bar J$ vanish by $\bar B=-2\bar A$ and \eqref{eq-Dreconstruct}.
\end{proof}

\begin{proposition}\label{prop-l1} Let $k_1\in C^\infty(X)$ be of degree $\ell=1$ with $\mathrm D\Ein(k_1)+3k_1=0$. Then $k_1=\cL_\xi\fg_0$ with $\xi\in C^\infty(X)$.
\end{proposition}

\begin{proof}
The idea is to use the changes of gauge to reduce the equations to a first order equation for $A$ alone. This equation is singular at the radius where $V_0$ is maximal, and requiring the solution to be smooth there leaves only the solutions that come from changes of gauge. To that end, we first subtract $\cL_{\xi_1}\fg_0$ with the $1$-form $\xi_1=I\,Y\dd r\in C^\infty(X)$, so that we may assume $I=0$. The changes of gauge preserving $I=0$ are those with $a=\frac2rb-b'$, and we first show that on the open interval $(r_b,r_c)$ every smooth solution with $I=0$ is of the form $\cL_\xi\fg_0$ for such a $\xi$, with $b\in C^\infty(r_b,r_c)$.

By \eqref{eq-gauge}, subtracting $\cL_\xi\fg_0$ changes $J$ by $-\left(-\frac{2f}{r}b'+\frac{4f-2}{r^2}b\right)$, so we can reach $J=0$ by solving the first order equation $-\frac{2f}{r}b'+\frac{4f-2}{r^2}b=J$. Note that its leading coefficient does not vanish on $(r_b,r_c)$, so the resulting $A$ and $B$ are smooth there. In the gauge $I=J=0$, the $(r\vartheta)$ equation \eqref{eq-Mrth} gives
\[
  B=-2\,\frac{r^2fA'+(3M-r)A}{2r^3+M-r}
\]
away from the single zero of the denominator in $(r_b,r_c)$, where $B$ is determined by continuity. After substituting this, one can check that the angular equation holds identically and that the $(\tau\tau)$ equation is of second order in $A$, while the $(rr)$ equation \eqref{eq-Mrr} becomes
\[
  rf\,(M-r^3)\,A'+\left(2M+r^3-9Mr^2\right)A=0 .
\]

That is, the perturbation is determined by $A$, which solves this first order equation. The coefficient $rf(M-r^3)$ of $A'$ vanishes in $(r_b,r_c)$ only at $r_s=M^{1/3}$, where $V_0$ is maximal, so the solutions form a one-dimensional space on each of the intervals $(r_b,r_s)$ and $(r_s,r_c)$. Using $M=r_s^3$, a direct computation shows that near $r_s$ the equation reads $(r-r_s)(1+O(r-r_s))A'=(1+O(r-r_s))A$, and its solutions on either side are $c_\pm(r-r_s)(1+O(r-r_s))$. A solution which is $C^1$ across $r_s$ has $c_+=c_-$, so the smooth solutions on $(r_b,r_c)$ form a space of dimension at most one. On the other hand, the changes of gauge which preserve $I=J=0$ give a one-dimensional space of smooth solutions, which are non-zero, since $A=\frac12f'a\equiv0$ would force $a\equiv0$ and $b=cr^2$, and this changes $J$ by $-2c$. This proves the claim.

It remains to show that $\xi$ is smooth across the horizons. By \eqref{eq-gauge} we have $A=\frac12f'a$ and $J=\frac{2f}{r}a-\frac{2b}{r^2}$, where $A$ and $J$, the mode functions of $k_1$, are smooth on $[r_b,r_c]$. Since $f'(r_j)\ne0$, we can solve these for $a=2A/f'$ and $b=rfa-\frac12r^2J$ near $r_j$, and so $\xi\in C^\infty(X)$.
\end{proof}

\begin{proposition}\label{prop-l0} Let $k_0\in C^\infty(X)$ be of degree $\ell=0$ with $\mathrm D\Ein(k_0)+3k_0=0$. Then $k_0=\cL_\xi\fg_0$ with $\xi=a\,\dd r\in C^\infty(X)$.
\end{proposition}

\begin{proof}
In degree zero, varying the mass and rescaling $V_0$ give static deformations which do not come from changes of gauge, and the point is that no combination of them preserves both surface gravities. To see this, we first subtract $\cL_\xi\fg_0$ with $\xi=a\,\dd r$ and $a=rJ/(2f)$, which gives a solution with $J=0$ on $(r_b,r_c)$. In this gauge the $(\tau\tau)$ equation \eqref{eq-Mtt} reads $rfB'=(3r^2-1)B$ and the $(rr)$ equation \eqref{eq-Mrr} reads $-2rfA'=(3r^2-1)B$, while the angular equation \eqref{eq-MP} is a combination of these two and their derivatives. Since $(rf)'=1-3r^2$, the solutions form the two-parameter family
\[
  B=\frac{2c_1}{rf},\qquad A=c_2-\frac{c_1}{rf},\qquad c_1,c_2\in\R .
\]
The derivative of the Schwarzschild--de~Sitter metrics with respect to $M$, at fixed $r$, is the tensor $k_M$ with $k_{\tau\tau}=\partial_Mf=-2/r$ and $h=\partial_M(f^{-1})\dd r^2=2(rf^2)^{-1}\dd r^2$, and the derivative of the scaling $V_0\mapsto(1+t)V_0$ is $k_V=2V_0^2\dd\tau^2$. It is straightforward to check that the family above is $c_1k_M+c_2k_V$, and so on $(r_b,r_c)$ we have
\[
  k_0=c_1k_M+c_2k_V+\cL_\xi\fg_0,\qquad \xi=a\,\dd r,\quad a=\frac{rJ}{2f},
\]
where $J$ is the mode function of $k_0$, which is smooth on $[r_b,r_c]$.

It remains to impose the conditions at the horizons. Note that $a$ has at most simple poles at $r_b$ and $r_c$, and we write $a=p_j(r-r_j)^{-1}+a_j+O(r-r_j)$. Smoothness of $A=c_2-\frac{c_1}{rf}+\frac12f'a$ at $r_j$ forces the pole to cancel, which gives $p_j=2c_1/(r_jf'(r_j)^2)$, and then the poles of $B$ cancel as well. Expanding \eqref{eq-fixedkappa} to zeroth order in $r-r_j$, we obtain
\[
  0=2c_1\left(\frac{1}{r_j^2f'(r_j)}+\frac{f''(r_j)}{r_jf'(r_j)^2}\right)+c_2,\qquad\text{that is,}\qquad c_2=-c_1\,\partial_M\log\kappa_j ,
\]
where we used $\partial_Mr_j=2/(r_jf'(r_j))$ and $\partial_Mf'=2/r^2$. If $c_1\ne0$, the condition at both horizons gives $\partial_M\log(\kappa_b/\kappa_c)=0$. But one can quickly check that $\kappa_b/\kappa_c$ is strictly decreasing in $M$, for instance by writing it as $u(u+2)/(2u+1)$ with $u=r_c/r_b$, which decreases with $M$. Therefore $c_1=0$, and hence $c_2=0$ and $p_j=0$. In particular, $a$ is smooth on $[r_b,r_c]$, and we obtain $\xi=a\,\dd r\in C^\infty(X)$ and $k_0=\cL_\xi\fg_0$.
\end{proof}

\begin{proof}[Proof of Theorem~\ref{thm-sdsnondeg}] Let $k\in C^{2,\alpha}(X)$ with $\mathrm D\Ein(k)+3k=0$. We first change the gauge so that $k$ becomes smooth, and then apply Propositions~\ref{prop-lge2}, \ref{prop-l1} and~\ref{prop-l0} to each of its modes. By Proposition~\ref{prop-kernel} there is a $1$-form $\xi'\in C^{3,\alpha}(X)$ with $\div(\cL_{\xi'}\fg_0)=\div(k)$. Setting $k'=k-\cL_{\xi'}\fg_0$, we have $\div(k')=0$, and $\mathrm D\Ein(k')+3k'=0$, since Lie derivatives of an Einstein metric solve the linearised equation. In particular $Lk'=0$, so $k'$ is smooth by elliptic regularity.

By Lemma~\ref{lem-moderegular}, every mode $k'_\ell$ of $k'$ lies in $C^\infty(X)$. Note that the projection onto degree $\ell$ is an average over rotations, which are isometries of $\fg_0$, so it commutes with $\mathrm D\Ein$ and $\div$. In particular, $\mathrm D\Ein(k'_\ell)+3k'_\ell=0$ and $\div(k'_\ell)=0$. By Propositions~\ref{prop-lge2}, \ref{prop-l1} and~\ref{prop-l0}, we have $k'_\ell=\cL_{\xi_\ell}\fg_0$ with $\xi_\ell\in C^\infty(X)$, so that $\div(\cL_{\xi_\ell}\fg_0)=0$, and then $\xi_\ell=0$ by part (a) of Proposition~\ref{prop-kernel}. Therefore every mode of $k'$ vanishes, and we obtain $k'=0$ and $k=\cL_{\xi'}\fg_0$. Finally, $L$ is an isomorphism by part (b) of Proposition~\ref{prop-kernel}.
\end{proof}

%

\section{Constructing the static solutions}\label{sec-clusters} Throughout this section, $(\mathcal M_0,g_0,V_0)$ is taken to be either the de~Sitter static patch or the Schwarzschild--de~Sitter solution of mass $M\in(0,3^{-3/2})$, and $\fg_0=V_0^2\dd\tau^2+g_0$ is the associated Riemannian signature spacetime metric. As in Section~\ref{ss-strategy}, $p_*$ is a point on the axis satisfying $\nabla V_0(p_*)=0$, and we fix $N\geq1$ and mass ratios $\mu=(\mu_1,\dots,\mu_N)\in(0,\infty)^N$. Our main result is the following theorem, which we prove in this section.

\begin{theorem}\label{thm-props} There exists $m_0>0$ such that for every $m\in(0,m_0)$ there is an axially symmetric regular static initial data set $(\mathcal M_m,g_m,V_m)$ satisfying the following.
\begin{enumerate}[(i)]
\item $\mathcal M_m$ is $\mathcal M_0$ with $N$ disjoint open balls removed, and its boundary consists of $\partial\mathcal M_0$ and $N$ small additional horizons $H_1,\dots,H_N$.
\item As $m\to0$, $\fg_m=V_m^2\dd\tau^2+g_m$ converges to $\fg_0$ in $C^{2,\alpha}(X)$ on compact subsets of $\mathcal M_0\setminus\{p_*\}$. The horizons $H_1,\dots,H_N$ shrink to $p_*$, and after rescaling by $m^{-2}$, the metric $g_m$ near each $H_a$ converges smoothly on compact sets, up to and including $H_a$, to the Schwarzschild metric of mass $\mu_a$.
\item The components of $\partial\mathcal M_0$ have the same surface gravities as for $\fg_0$, and each $H_a$ has surface gravity $V_0(p_*)/(4\mu_am)$.
\end{enumerate}
\end{theorem}

Theorems~\ref{thm-dS} and~\ref{thm-SdS} follow from (i)--(iii) and the following corollary.

\begin{corollary}\label{cor-stable} For $m$ small, the horizons $H_1,\dots,H_N$ and, for Schwarzschild--de~Sitter, the black hole horizon $\{r=r_b\}$ are strictly stable, and the cosmological horizon is unstable.
\end{corollary}

\begin{proof}
Let $H$ be a horizon of a regular static initial data set, with unit normal $n$ and Gauss curvature $K_H$. Since $H$ is totally geodesic and $R_g=6$ by the trace of \eqref{eq-problem}, the Gauss equation gives $\Ric(n,n)=3-K_H$, and the second variation of area is $\int_H\left(|\nabla\psi|^2+(K_H-3)\psi^2\right)$. In particular, $H$ is strictly stable if $K_H>3$. If $H$ is a sphere of area larger than $4\pi/3$, then $\psi=1$ and the Gauss--Bonnet theorem show that $H$ is unstable. By (ii), the Gauss curvature of $H_a$ is $(4\mu_a^2m^2)^{-1}(1+o(1))>3$. Near each horizon $H$ of $\fg_0$ the metrics converge in $C^{2,\alpha}$ on $X$ across $H$, so the induced metrics on these horizons converge in $C^{2,\alpha}$ and their Gauss curvatures converge uniformly. For Schwarzschild--de~Sitter we have $K_H=r_j^{-2}$ and $r_jf'(r_j)=1-3r_j^2$, which is positive at $r_b$ and negative at $r_c$. In particular $r_b^{-2}>3$, and the horizon $\{r=r_b\}$ has $K_H>3$ for $m$ small. The cosmological horizon is a sphere whose area converges to $4\pi r_c^2>4\pi/3$, respectively to $4\pi$ for de~Sitter space, so it is unstable.
\end{proof}

\subsection{The positions of the small black holes}\label{ss-NH} The locations of the small black holes are determined following the same heuristic as the numerical solutions of \cite{DGSW}, comparing to the Newtonian situation. Let $z$ be the signed distance from $p_*$ along the axis (with respect to $g_0$) such that $z>0$ on $\{\vartheta=0\}$ for de~Sitter space, and increasing with $r$ along $\{\vartheta=0\}$ for Schwarzschild--de~Sitter (see Figure~\ref{fig-config}, where $z=0$ is at $p_*$ and $z$ increases to the right). Point masses $\mu_1m,\dots,\mu_Nm$ on the axis, at signed distances $z_1>\dots>z_N$ from $p_*$, are in equilibrium in Newtonian gravity with potential $\log V_0$ if $(z_1,\dots,z_N)$ is a critical point of
\[
  \Phi(z_1,\dots,z_N)=\sum_a\mu_a\log V_0(z_a)-m\sum_{a<b}\frac{\mu_a\mu_b}{z_a-z_b}.
\]

Let $K=-\partial_z^2\log V_0(p_*)$, which is $1$ for de~Sitter space, since $V_0=\cos z$ along the axis, and $3$ for Schwarzschild--de~Sitter, since $\partial_z^2\log V_0(p_*)=\frac12f''(M^{1/3})=-3$. Using the fact that $\nabla V_0(p_*)=0$, Taylor expansion along the axis gives
\begin{equation}\label{eq-kdef}
  \log V_0=\log V_0(p_*)-\frac K2\,z^2+O(|z|^3).
\end{equation}
We will adjust the positions by writing $z_a=D\zeta_a$, where $D>0$ depends on $m$ while $\zeta$ is independent of $m$, as we will take $m$ to zero. By \eqref{eq-kdef},
\[
  \Phi(D\zeta_1,\dots,D\zeta_N)=\left(\sum_a\mu_a\right)\log V_0(p_*)-\frac{KD^2}2\sum_a\mu_a\zeta_a^2-\frac mD\sum_{a<b}\frac{\mu_a\mu_b}{\zeta_a-\zeta_b}+O(D^3|\zeta|^3).
\]
We choose $D=(m/K)^{1/3}$, so that the coefficients $KD^2$ and $m/D$ are equal and
\[
  \Phi(D\zeta_1,\dots,D\zeta_N)=\left(\sum_a\mu_a\right)\log V_0(p_*)+KD^2\,\widehat\Phi(\zeta)+O(D^3|\zeta|^3),
\]
where $\widehat\Phi$ is given by
\[
  \widehat\Phi(\zeta)=-\frac12\sum_a\mu_a\zeta_a^2-\sum_{a<b}\frac{\mu_a\mu_b}{\zeta_a-\zeta_b}
\]
on $\mathcal C=\{\zeta\in\R^N:\zeta_1>\zeta_2>\dots>\zeta_N\}$. Up to the error term, the critical points of $\Phi$ therefore correspond to those of $\widehat\Phi$. Similar to Moulton's work on the Newtonian analogue \cite{Moulton}, we see that the critical point of $\widehat\Phi$ is unique.
\begin{lemma}\label{lem-moulton} On $\mathcal C$ we have $\Hess\widehat\Phi\leq-\operatorname{diag}(\mu)$, and therefore $\widehat\Phi$ has exactly one critical point $\zeta^*\in\mathcal C$.
\end{lemma}

\begin{proof}
For $v\in\R^N$,
\[
  v^{\rm T}\Hess\widehat\Phi(\zeta)\,v=-\sum_a\mu_av_a^2-2\sum_{a<b}\frac{\mu_a\mu_b(v_a-v_b)^2}{(\zeta_a-\zeta_b)^3}\leq-\sum_a\mu_av_a^2 ,
\]
since $\zeta_a-\zeta_b>0$ for $a<b$ on $\mathcal C$. Moreover $\widehat\Phi\to-\infty$ at $\partial\mathcal C$ and as $|\zeta|\to\infty$ in $\mathcal C$, so $\widehat\Phi$ attains a maximum, and since $\Hess\widehat\Phi$ is negative definite, this is its only critical point in the convex set $\mathcal C$.
\end{proof}

\subsection{Approximate solutions}\label{sec-approx} In this section we construct an approximate solution $\tilde\fg$ with a small black hole at each of $N$ points $q_a$ of the axis near $p_*$, and we bound its error $\cN(\tilde\fg)$ in Proposition~\ref{prop-error}. Fix a closed ball $\mathcal Z\subset\mathcal C$ centred at the critical point $\zeta^*$, and for $N>1$ set $\beta_0=\frac14\min\{\zeta_a-\zeta_{a+1}:\zeta\in\mathcal Z,\ 1\leq a<N\}>0$. In the case $N=1$, we simply choose $\beta_0=1$. For $\zeta\in\mathcal Z$, let $q_a=q_a(\zeta)\in\mathcal M_0$ be the point of the axis with $z(q_a)=z_a=D\zeta_a$, so that the points $q_a$ have separation of at least $4\beta_0D$.

To approximate a small black hole at a point $p$ of the axis close to $p_*$, we work in $g_0$-normal coordinates $x=(x^1,x^2,x^3)$ centred at $p$, with $\partial_{x^3}=\partial_z$ on the axis. Since $p$ will later be each of the points $q_a$, which depend on $m$ and $\zeta$, we need these coordinates on a ball of fixed size independent of $p$. We fix some $\delta>0$ so that, whenever $|z(p)|\leq\delta$, these normal coordinates centred at $p$ are defined on $\{|x|<3\delta\}$, which we ensure lies in the interior of $\mathcal M_0$. The group $O(2)$ acts by isometries fixing $p$, so it acts linearly in these coordinates, by rotations about the $x^3$-axis and reflections in the planes containing it. Let $V_p=V_0(p)$, and consider the flat metric $\fg_{\rm fl}=V_p^2\dd\tau^2+g_{\R^3}$, which approximates $\fg_0$ near $p$, where $g_{\R^3}=\delta_{ij}\dd x^i\dd x^j$.

Far from $p$, a Schwarzschild black hole of small mass $\bar m$ at $p$ is approximated by $\fg_{\rm fl}+\bar m\,\widehat h$, where
\begin{equation}\label{eq-hhat}
  \widehat h=-\frac{2V_p^2}{|x|}\dd\tau^2+\frac1{|x|}\left(\delta_{ij}+\frac{x_ix_j}{|x|^2}\right)\dd x^i\dd x^j,
\end{equation}
is the term of first order in $\bar m$ of the Schwarzschild metric in shifted isotropic coordinates, with its lapse multiplied by $V_p$ (see \eqref{eq-Ginexp}). Let $L_{\rm fl}k=\mathrm D\Ein(k)-\frac12\cL_{\div(k)}\fg_{\rm fl}$ be the operator \eqref{eq-L} at $\fg_{\rm fl}$, without the cosmological term.

\begin{lemma}\label{lem-hhat} On $\R^3\setminus\{0\}$ we have $\div(\widehat h)=0$ and $\mathrm D\Ein(\widehat h)=0$ at $\fg_{\rm fl}$, so $L_{\rm fl}\widehat h=0$.
\end{lemma}

\begin{proof}
Since $\fg_{\rm fl}$ is flat and $\widehat h$ is independent of $\tau$, the divergence of $\widehat h$ is $\partial_i\left((\delta_{ij}+x_ix_j|x|^{-2})|x|^{-1}\right)$, which vanishes by a direct computation. Furthermore, $\widehat h$ is the derivative at $\bar m=0$ of the Schwarzschild metrics of mass $\bar m$ with lapse multiplied by $V_p$, which are Ricci flat, and therefore $\mathrm D\Ein(\widehat h)=0$.
\end{proof}

On $\mathcal M_0$ we replace $\widehat h$ by a solution $\Theta$ of $L\Theta=0$ on $\mathcal M_0\setminus\{p\}$ which agrees with $\widehat h$ near $p$ up to a less singular term, so that $\fg_0+\bar m\,\Theta$ approximates a small black hole at $p$ in the background $\fg_0$. To find $\Theta$, we solve for the less singular term in weighted H\"older spaces, which prescribe the rate at which a tensor may blow up at $p$. Let $w=\min\{\operatorname{dist}(\cdot,p),\delta\}$ on $\mathcal M_0\setminus\{p\}$. For $\nu\in\R$ let $C^{k,\alpha}_{\nu}$ be the space of tensors $u$ on $\mathcal M_0\setminus\{p\}$ which are in $C^{k,\alpha}(X)$ away from $p$ and have finite norm
\begin{equation}\label{eq-weightednorm}
  \|u\|_{C^{k,\alpha}_\nu}=\sup_x\,w(x)^{-\nu}\left(\sum_{j\leq k}w(x)^j|\nabla^ju|(x)
  +w(x)^{k+\alpha}[\nabla^ku]_{\alpha,B(x,w(x)/2)}\right).
\end{equation}
That is, elements of $C^{k,\alpha}_\nu$ are $O(\operatorname{dist}(\cdot,p)^\nu)$ near $p$, with $j$-th derivatives $O(\operatorname{dist}(\cdot,p)^{\nu-j})$. By Proposition~\ref{prop-conical}, for $\nu\in(-1,0)$ the operator $L:C^{2,\alpha}_\nu\to C^{0,\alpha}_{\nu-2}$ on $\mathcal M_0\setminus\{p\}$ is an isomorphism, and the norm of its inverse is bounded independently of $p$ in compact subsets of the interior of the axis. Here $\nu>-1$ allows the singularity at $p$ to be removed, and $\nu<0$ excludes the constant solutions of $L_{\rm fl}k=0$ in the blow-up argument of the proof.

From now on we fix $\nu\in(-\frac1{20},0)$. Any $\nu\in(-1,0)$ would do for the linear theory, and the bound $|\nu|<\frac1{20}$ is needed only in Proposition~\ref{prop-balance}. To define $\Theta$ on all of $\mathcal M_0$, we cut off $\widehat h$ with a function $\chi_0$ equal to $1$ on $\{|x|\leq\delta\}$ and to $0$ outside $\{|x|\leq2\delta\}$.

\begin{lemma}\label{lem-Green} There is a unique $\Theta=\chi_0\widehat h+\Theta_1$ with $\Theta_1\in C^{2,\alpha}_\nu(\mathcal M_0\setminus\{p\})$ and $L\Theta=0$ on $\mathcal M_0\setminus\{p\}$. Uniformly in $p$, $\Theta_1$ is smooth with $|\nabla^j\Theta_1|\leq C_j\operatorname{dist}(\cdot,p)^{\nu-j}$ for every $j$, and
\begin{equation}\label{eq-gaugedefect}
  \mathrm D\Ein(\Theta)+3\Theta=\frac12\cL_{\div(\Theta)}\fg_0,\qquad |\nabla^j\div(\Theta)|\leq C_j\operatorname{dist}(\cdot,p)^{\nu-1-j}\quad\text{on }\mathcal M_0\setminus\{p\}.
\end{equation}
\end{lemma}

\begin{proof}
We find $\Theta_1$ by solving $L\Theta_1=-L(\chi_0\widehat h)$. In the coordinates $x$, the coefficients of $L-L_{\rm fl}$ are $O(|x|)$ at second order and $O(1)$ at first and zeroth order. Since $L_{\rm fl}\widehat h=0$, we obtain $L(\chi_0\widehat h)=O(|x|^{-2})$, which lies in $C^{0,\alpha}_{\nu-2}$ with bounded norm because $\nu<0$, and Proposition~\ref{prop-conical} gives a unique $\Theta_1$. The bounds on the higher derivatives of $\Theta_1$ follow by applying Lemma~\ref{lem-B2} to its derivatives. The identity in \eqref{eq-gaugedefect} is simply $L\Theta=0$, written out using $L\Theta=\mathrm D\Ein(\Theta)+3\Theta-\frac12\cL_{\div(\Theta)}\fg_0$. Finally $\div(\Theta_1)=O(\operatorname{dist}(\cdot,p)^{\nu-1})$, and $\div(\chi_0\widehat h)=O(|x|^{-1})$, because $\widehat h$ is divergence free for $\fg_{\rm fl}$ and the Christoffel symbols of $\fg_0$ and $\fg_{\rm fl}$ differ by $O(1)$. The derivatives are estimated in the same way.
\end{proof}

We now take $p=q_a$ for each $a$. For $\zeta\in \mathcal Z$, let $\Theta_a=\chi_0\widehat h_a^{(0)}+\Theta_{a,1}$ be the tensor of Lemma~\ref{lem-Green} with $p=q_a$, where $\widehat h_a^{(0)}$ is $\widehat h$ in $g_0$-normal coordinates at $q_a$, with $V_p=V_0(q_a)$. We choose the masses $m_a^{(0)}=\mu_am\,V_0(q_a)/V_0(p_*)$, so that $V_0(q_a)/(4m_a^{(0)})$ is the surface gravity $V_0(p_*)/(4\mu_am)$ of Theorem~\ref{thm-props}~(iii), and put
\[
  \fg_{\rm out}=\fg_0+\sum_am_a^{(0)}\Theta_a,\qquad \fg^{\rm ext}_a=\fg_0+\sum_{b\ne a}m_b^{(0)}\Theta_b .
\]
That is, $\fg_{\rm out}$ contains the approximate black holes at all of the points $q_b$, and $\fg^{\rm ext}_a$ contains all but the one at $q_a$. Near $q_a$ we compare $\fg^{\rm ext}_a$ with $\fg_0$ on $U_a=\{\operatorname{dist}_{g_0}(\cdot,q_a)<2\beta_0D\}$. Since the points $q_a$ have separation at least $4\beta_0D$, these sets are disjoint and $\operatorname{dist}(\cdot,q_b)\geq2\beta_0D$ on $U_a$ for $b\ne a$, and by Lemma~\ref{lem-Green} we obtain
\begin{equation}\label{eq-BaG0}
  |\nabla^j(\fg^{\rm ext}_a-\fg_0)|\leq C_j\,m\,D^{-1-j}\quad\text{on }U_a,\qquad j\geq0 .
\end{equation}
Write $\fg^{\rm ext}_a=(V^{\rm ext}_a)^2\dd\tau^2+g^{\rm ext}_a$, and let $x=x_a$ be $g^{\rm ext}_a$-normal coordinates centred at $q_a$, with $\partial_{x^3}$ tangent to the axis in the direction of increasing $z$. For $m$ sufficiently small they are defined on $U_a$, and $O(2)$ acts linearly on them. We expand $\fg^{\rm ext}_a$ about the flat metric $\fg_{{\rm fl},a}=V_a^2\dd\tau^2+g_{\R^3}$, where $V_a=V^{\rm ext}_a(q_a)$. The gradient of $V^{\rm ext}_a$ at $q_a$ is tangent to the axis by symmetry, and with
\[
  \gamma_a=\partial_{x^3}\log V^{\rm ext}_a(q_a),\qquad h_{{\rm lin},a}=2V_a^2\gamma_a\,x^3\dd\tau^2,
\]
the term of degree one in the expansion is $h_{{\rm lin},a}$ (Lemma~\ref{lem-Ba}). This is the term that matters. In Section~\ref{sec-nonlinear} the obstruction is computed by pairing with the translation of the $a$-th black hole along the axis, which is odd under the reflection $\mathcal R_a:x^3\mapsto-x^3$, and $h_{{\rm lin},a}$ is the largest odd term of the expansion.

\begin{lemma}\label{lem-Ba} For all sufficiently small $m$, the following hold uniformly for $\zeta\in\mathcal Z$.
\begin{enumerate}[(i)]
\item On $\{|x_a|<\beta_0D\}$ we have $\fg^{\rm ext}_a=\fg_{{\rm fl},a}+h_{{\rm lin},a}+e_a^{(2)}+e_a^{(3)}$, where $e_a^{(2)}$ has homogeneous quadratic coefficients, is $\mathcal R_a$-even and satisfies $|e_a^{(2)}|\leq C|x|^2$, and $|\nabla^je_a^{(3)}|\leq CD^{-1}|x|^{3-j}$ for $j\leq3$.
\item $V_a=V_0(p_*)(1+O(D^2))$ and $m_a^{(0)}=\mu_am(1+O(D^2))$.
\item $|\gamma_a|\leq CD$.
\end{enumerate}
\end{lemma}

\begin{proof}
(i) By \eqref{eq-BaG0} and $m=KD^3$, on $U_a$ we have $|\nabla^j\Rm(g^{\rm ext}_a)|\leq C_jD^{-j}$ and, using $\nabla V_0(p_*)=0$, $|\nabla\log V^{\rm ext}_a|\leq CD$ and $|\nabla^j\log V^{\rm ext}_a|\leq C_jD^{2-j}$ for $j\geq2$. After rescaling $\{|x|<2\beta_0D\}$ to unit size, all derivatives of the curvature and of $\log V^{\rm ext}_a-\log V_a$ are $O(D^2)$, and (i) follows by Taylor expansion to second order in normal coordinates. Here is where we use normal coordinates for $g^{\rm ext}_a$. In them the spatial metric is $\delta_{ij}+O(|x|^2)$, so the only term of degree one is $\gamma_ax^3$, which comes from $\log V^{\rm ext}_a$. Finally, $\mathcal R_a$ is the rotation by $\pi$ about the $x^3$-axis followed by $x\mapsto-x$, so an axially symmetric tensor with quadratic coefficients, such as $e^{(2)}_a$, is $\mathcal R_a$-even.

(ii) This follows from \eqref{eq-kdef} and \eqref{eq-BaG0}, since $|z_a|=D|\zeta_a|\leq CD$ and $m/D=KD^2$.

(iii) This is the bound $|\nabla\log V^{\rm ext}_a|\leq CD$ on $U_a$, from the proof of (i).
\end{proof}

As explained in Section~\ref{ss-strategy}, we fix the surface gravities of the small black holes rather than their masses. Let
\begin{equation}\label{eq-kappaa}
  \kappa_a=\frac{V_0(p_*)}{4\mu_am}\qquad(a=1,\dots,N),
\end{equation}
independently of $\zeta$, and $m_a=V_a/(4\kappa_a)=\mu_amV_a/V_0(p_*)$, so that $m_a=m_a^{(0)}(1+O(m/D))$. We used $V_0(q_a)$ rather than $V_a$ to define the masses $m_a^{(0)}$ in $\fg_{\rm out}$, since $V_a$ depends on the masses of the other black holes, and the difference appears in the term $e_{{\rm mis},a}$ below. The Schwarzschild metric of mass $m_a$ with lapse multiplied by $V_a$ is, in shifted isotropic coordinates,
\[
  \fg^{(a)}_{\rm in}=V_a^2\left(\frac{1-\frac{m_a}{2R}}{1+\frac{m_a}{2R}}\right)^2\dd\tau^2
  +\left(1+\frac{m_a}{2R}\right)^4\left(\dd R^2+R^2\dd\Omega^2\right),\qquad R=|x_a|-\frac{m_a}2,
\]
on $\{|x_a|\geq m_a\}$. It satisfies $\Ein(\fg^{(a)}_{\rm in})=0$, its horizon $\{|x_a|=m_a\}$ has surface gravity $V_a/(4m_a)=\kappa_a$, and it is spherically symmetric in the coordinates $x_a$. For $|x_a|\geq2m_a$,
\begin{equation}\label{eq-Ginexp}
  \fg^{(a)}_{\rm in}=\fg_{{\rm fl},a}+m_a\widehat h_a+e_{{\rm in},a},\qquad |\nabla^je_{{\rm in},a}|\leq C_jm^2|x_a|^{-2-j},
\end{equation}
where $\widehat h_a$ is $\widehat h$ with $V_p=V_a$ in the coordinates $x_a$, and $e_{{\rm in},a}$ is $\mathcal R_a$-even. The isotropic radius is shifted by $\frac{m_a}2$ so that the first order term $\widehat h_a$ is divergence free (Lemma~\ref{lem-hhat}).

We interpolate between $\fg^{(a)}_{\rm in}$ and $\fg_{\rm out}$ on an annulus of radius $r_1=m^{2/5}$ about $q_a$, so that $m/r_1\to0$ and $r_1/D\to0$ as $m\to0$. The exponent $\frac25$ is chosen so that the errors in Proposition~\ref{prop-balance} are smaller than its leading term. Let $\chi\in C^\infty([0,\infty))$ with $\chi=1$ on $[0,1]$ and $\chi=0$ on $[2,\infty)$, and let $\chi_{1,a}=\chi(|x_a|/r_1)$. On $\mathcal M_{m,\zeta}=\mathcal M_0\setminus\bigcup_a\{|x_a|<m_a\}$ we define
\begin{equation}\label{eq-Gtilde}
  \tilde\fg=\sum_a\chi_{1,a}\fg^{(a)}_{\rm in}+\left(1-\sum_a\chi_{1,a}\right)\fg_{\rm out} .
\end{equation}
For $m$ small, $\tilde\fg$ is an axially symmetric metric of the form $\tilde V^2\dd\tau^2+\tilde g$, and $(\tilde g,\tilde V)$ has non-degenerate horizons. These are the horizons of $\fg_0$, with their surface gravities, since the $\Theta_a$ are smooth on $X$ near them, and $N$ small horizons with surface gravities $\kappa_a$. We use $\tilde\fg$ as the reference metric in \eqref{eq-N}, so that $\cN(\tilde\fg)=\Ein(\tilde\fg)+3\tilde\fg$.

We now define the weighted spaces on $\mathcal M_{m,\zeta}$. The weight should be comparable with the distance to the nearest black hole, and with $m$ near its horizon. Let $d_a=\operatorname{dist}_{g_0}(\cdot,q_a)$ and
\[
  w_m=w_{m,\zeta}=\min\left\{\delta,\ m+\min_ad_a\right\},
\]
with $\delta$ as before. The spaces $C^{k,\alpha}_{\nu}(\mathcal M_{m,\zeta})$ are defined by \eqref{eq-weightednorm} with $w$ replaced by $w_m$, where near each small horizon $H$ the H\"older quotients are taken on $X$ after rescaling by $m$. We write $\|u\|=\|u\|_{C^{2,\alpha}_\nu}$ and $\|f\|=\|f\|_{C^{0,\alpha}_{\nu-2}}$ for the norms of the domain and the range of the linearised operator.

To estimate the error of $\tilde\fg$ on the annulus $\mathcal A_a=\{r_1\leq|x_a|\leq2r_1\}$, we expand both metrics about $\fg_{{\rm fl},a}$. On $\mathcal A_a$ we have $\fg_{\rm out}=\fg^{\rm ext}_a+m_a^{(0)}\Theta_a$, and therefore
\[
  \tilde\fg=\fg_{{\rm fl},a}+m_a\widehat h_a+\chi_{1,a}e_{{\rm in},a}+(1-\chi_{1,a})e_{{\rm out},a},\qquad
  e_{{\rm out},a}=h_{{\rm lin},a}+e^{(2)}_a+e^{(3)}_a+m_a^{(0)}\Theta_{a,1}+e_{{\rm mis},a},
\]
where $e_{{\rm mis},a}=m_a^{(0)}\widehat h^{(0)}_a-m_a\widehat h_a$ comes from the change of coordinates, lapse and mass.

\begin{lemma}\label{lem-mis} $|\nabla^je_{{\rm mis},a}|\leq Cm^{5/3}|x_a|^{-1-j}$ on $\{m\leq|x_a|\leq\beta_0D\}$, for $j\leq3$.
\end{lemma}

\begin{proof}
By \eqref{eq-BaG0}, the $g_0$-normal coordinates $x^{(0)}$ at $q_a$ are functions of the $g^{\rm ext}_a$-normal coordinates $x$ with $x^{(0)}(0)=0$, $|\partial_jx^{(0)i}(0)-\delta^i_j|\leq Cm/D$ and $|\partial^jx^{(0)}|\leq C_jmD^{-j}$ for $j\geq2$. Furthermore, $|V_0(q_a)^2-V_a^2|\leq Cm/D$ and $|m_a^{(0)}-m_a|\leq Cm^2/D$. Since the coefficients of $\widehat h$ are $O(|x|^{-1})$, with $j$-th derivatives $O(|x|^{-1-j})$, we obtain $|e_{{\rm mis},a}|\leq C\left(\frac mD+\frac{m|x|}{D^2}\right)\frac m{|x|}\leq C\frac{m^2}{D|x|}$, and similarly for the derivatives. Finally $m^2/D=K^{1/3}m^{5/3}$.
\end{proof}

We now bound the error $\cN(\tilde\fg)$. We split it into the pieces below because in Section~\ref{sec-nonlinear} it is paired with the translations of the small black holes, and there the leading term comes from the commutator term $E_{{\rm c},a}$, which contains $h_{{\rm lin},a}$.

\begin{proposition}\label{prop-error} The tensor $E=\cN(\tilde\fg)=\Ein(\tilde\fg)+3\tilde\fg$ decomposes as $E=\sum_a(E_{{\rm in},a}+E_{{\rm c},a}+E_{{\rm Q},a})+E_{\rm out}$, where
\begin{align*}
  E_{{\rm in},a}&=3\chi_{1,a}\,\fg^{(a)}_{\rm in},\qquad
  E_{{\rm c},a}=\left[\mathrm D\Ein,\chi_{1,a}\right]\left(e_{{\rm in},a}-e_{{\rm out},a}\right),\\
  E_{\rm out}&=\left(1-\sum_a\chi_{1,a}\right)\left(\sum_bm_b^{(0)}\left(\mathrm D\Ein(\Theta_b)+3\Theta_b\right)+Q_1\right),
\end{align*}
with $\mathrm D\Ein$ taken at $\fg_{{\rm fl},a}$ in $E_{{\rm c},a}$ and at $\fg_0$ in $E_{\rm out}$. Here $Q_1$ and $E_{{\rm Q},a}$ are the remainders of order two in the expansions about $\fg_0$ and $\fg_{{\rm fl},a}$, given in the proof. The terms $E_{{\rm c},a}$ and $E_{{\rm Q},a}$ are supported in $\mathcal A_a$, and
\[
  |\nabla^jE_{{\rm Q},a}|\leq Cm^2r_1^{-4-j},\qquad |\nabla^jQ_1|\leq Cm^2w_m^{-4-j}.
\]
Consequently, uniformly for $\zeta\in\mathcal Z$,
\begin{equation}\label{eq-errornorm}
  \|E\|_{C^{0,\alpha}_{\nu-2}(\mathcal M_{m,\zeta})}\leq C\varepsilon_m,\qquad \varepsilon_m=m^{1/3}r_1^{1+|\nu|}=m^{\frac{11}{15}+\frac25|\nu|} .
\end{equation}
\end{proposition}

\begin{proof}
The supports of the $\chi_{1,a}$ are disjoint, so we may consider one black hole at a time. Since $\Ein(\fg^{(a)}_{\rm in})=0$, we have $E=3\fg^{(a)}_{\rm in}$ on $\{|x_a|\leq r_1\}$. Off the supports of the $\chi_{1,a}$ we have $E=\Ein(\fg_{\rm out})+3\fg_{\rm out}=\sum_bm_b^{(0)}\left(\mathrm D\Ein(\Theta_b)+3\Theta_b\right)+Q_1$, where $Q_1$ is the remainder of order two. Its bound follows from $|\nabla^j\Theta_b|\leq C\operatorname{dist}(\cdot,q_b)^{-1-j}$ and $\sum_b\operatorname{dist}(\cdot,q_b)^{-1}\leq Cw_m^{-1}$ near the black holes.

On $\mathcal A_a$ we write $\tilde\fg=\fg_{{\rm fl},a}+k$, with $k=m_a\widehat h_a+\chi_{1,a}e_{{\rm in},a}+(1-\chi_{1,a})e_{{\rm out},a}$, and expand $\Ein(\fg_{{\rm fl},a}+k)=\mathrm D\Ein(k)+Q_{\rm fl}(k)$, where $Q_{\rm fl}(k)$ is at least quadratic in $k$. Since $\mathrm D\Ein(\widehat h_a)=0$ and $\Ein(\fg^{(a)}_{\rm in})=0$, applying the same expansion to $\fg^{(a)}_{\rm in}$ and $\fg_{\rm out}$ gives on $\mathcal A_a$
\[
  E=3\chi_{1,a}\fg^{(a)}_{\rm in}+(1-\chi_{1,a})\left(\Ein(\fg_{\rm out})+3\fg_{\rm out}\right)+E_{{\rm c},a}+E_{{\rm Q},a},
\]
where $E_{{\rm Q},a}=Q_{\rm fl}(k)-\chi_{1,a}Q_{\rm fl}(m_a\widehat h_a+e_{{\rm in},a})-(1-\chi_{1,a})Q_{\rm fl}(m_a\widehat h_a+e_{{\rm out},a})$. On $\mathcal A_a$ we have $|\nabla^je_{{\rm in},a}|\leq Cm^2r_1^{-2-j}$, and by Lemmas~\ref{lem-Ba}, \ref{lem-mis} and~\ref{lem-Green},
\[
  |\nabla^je_{{\rm out},a}|\leq Cr_1^{-j}\left(|\gamma_a|r_1+r_1^2+r_1^3D^{-1}+mr_1^\nu+m^{5/3}r_1^{-1}\right)\leq Cr_1^{-j}\left(|\gamma_a|r_1+r_1^2+mr_1^\nu\right),
\]
since $r_1\leq D$ and $m^{5/3}r_1^{-1}\leq mr_1^{\nu}$. With $|\gamma_a|\leq CD$, these bounds and $|\nabla^j(m_a\widehat h_a)|$ are all at most $Cmr_1^{-1-j}$, and the bound on $E_{{\rm Q},a}$ follows.

For the weighted norms we use $w_m\leq Cr_1$ on the support of $E_{{\rm in},a}$ and $w_m\sim r_1$ on $\mathcal A_a$. We obtain $\|E_{{\rm in},a}\|\leq Cr_1^{2+|\nu|}$, $\|E_{{\rm Q},a}\|\leq Cr_1^{2+|\nu|}m^2r_1^{-4}\leq Cm$ and
\[
  \|E_{{\rm c},a}\|\leq Cr_1^{|\nu|}\left(\frac{m^2}{r_1^2}+|\gamma_a|r_1+r_1^2+mr_1^\nu\right)\leq C(\varepsilon_m+m),
\]
using $Dr_1^{1+|\nu|}\leq C\varepsilon_m$. On the support of $E_{\rm out}$ we have $w_m\leq C\operatorname{dist}(\cdot,q_b)$ for every $b$, and by \eqref{eq-gaugedefect} we have $\|E_{\rm out}\|\leq C(m+m^2r_1^{-2-\nu})\leq Cm$. Since $r_1^{2+|\nu|}\leq\varepsilon_m$ and $m\leq\varepsilon_m$, this proves \eqref{eq-errornorm}. The H\"older seminorms are estimated in the same way.
\end{proof}

\subsection{The model problems}\label{ss-models} In this section we determine, in weighted spaces, the kernels of the linearised operators at flat space with finitely many points removed and at the Euclidean Schwarzschild metric. After rescaling, $\tilde\fg$ is close to one of these at small scales, and they are the limits that appear in the blow-up argument of Section~\ref{sec-linear}.

Let $\fg_{\rm fl}$ and $L_{\rm fl}$ be as in Section~\ref{sec-approx}, for a constant lapse $V_p>0$. The operator $L_{\rm fl}$ is \eqref{eq-Lexplicit} without the curvature and cosmological terms, and it is a constant coefficient elliptic system on $\R^3$ (Lemma~\ref{lem-elliptic}).

\begin{lemma}\label{lem-middle} Let $\mathcal P\subset\R^3$ be finite and non-empty, $\nu\in(-1,0)$ and $d_{\mathcal P}(y)=\operatorname{dist}(y,\mathcal P)$. If $k$ solves $L_{\rm fl}k=0$ on $\R^3\setminus\mathcal P$ and $|k|\leq Cd_{\mathcal P}^\nu$, then $k=0$.
\end{lemma}

\begin{proof}
By part (b) of Lemma~\ref{lem-B5}, applied near each point of $\mathcal P$, $k$ extends to a smooth solution on $\R^3$. The extension is bounded by $C(1+|y|)^\nu$, and therefore vanishes by part (a) of Lemma~\ref{lem-B5}.
\end{proof}

Let $(S,g_S,V_S)$ be the unit-mass Schwarzschild data,
\[
  g_S=\frac{\dd\rho^2}{1-2/\rho}+\rho^2\dd\Omega^2,\qquad V_S=\sqrt{1-2/\rho},\qquad \rho\geq2,
\]
with surface gravity $\frac14$, and let $\fg_S=V_S^2\dd\tau^2+g_S$ with $\tau$ of period $8\pi$, which is the Euclidean Schwarzschild metric \cite{GH77}. As in Section~\ref{ss-lift}, we write $X$ for the manifold obtained from $S\times S^1$ by collapsing the circle over the horizon, which is $\R^2\times S^2$, and $\fg_S$ is a smooth metric on it. Near infinity we use shifted isotropic coordinates $y$ on $\{|y|\geq1\}$, defined by $|y|=R+\frac12$, where $g_S=(1+\frac1{2R})^4(\dd R^2+R^2\dd\Omega^2)$. In these coordinates the rotations of $S$ act linearly, and $\fg_S=\fg_{\rm fl}+\widehat h+O(|y|^{-2})$, where $\fg_{\rm fl}$ and $\widehat h$ are those of Section~\ref{sec-approx} with $V_p=1$. We write $L_S$ for the operator $L_Sk=\mathrm D\Ein(k)-\frac12\cL_{\div(k)}\fg_S$ at $\fg_S$.

For $\nu\in\R$, let $C^{k,\alpha}_\nu(S)$ be the space of tensors that lie in $C^{k,\alpha}(X)$ near the horizon and have finite norm \eqref{eq-weightednorm}, with a weight $w$ which equals $\rho$ for $\rho\geq3$. That is, elements of $C^{k,\alpha}_\nu(S)$ are $O(\rho^\nu)$, with $j$-th derivatives $O(\rho^{\nu-j})$ for $j\leq k$.

\begin{proposition}\label{prop-schw} Let $\nu\in(-1,0)$, and let $\vartheta$ be the polar angle from the axis, so that $y^3=|y|\cos\vartheta$.
\begin{enumerate}[(a)]
\item The function $\varphi=(\rho-1)\cos\vartheta$ is harmonic for $\fg_S$, and $\div(\cL_{\dd\varphi}\fg_S)=0$. On $\{|y|\geq4\}$, we have $\dd\varphi=\dd y^3+\psi$, where $|\nabla^j\psi|\leq C_j|y|^{-1-j}$ for all $j$. The tensor $T=\cL_{\dd\varphi}\fg_S=2\nabla^2\varphi$ is non-zero, lies in $C^{2,\alpha}_{-2}(S)$, and satisfies $L_ST=0$.
\item $\ker\left(L_S:C^{2,\alpha}_\nu(S)\to C^{0,\alpha}_{\nu-2}(S)\right)=\R\,T$.
\end{enumerate}
\end{proposition}

The tensor $T$ is the infinitesimal translation of the black hole along the axis, in a gauge in which $\div(T)=0$. Note that $T$ is not removed by a decaying change of gauge, since $\nabla\varphi$ tends to $\partial_{y^3}$ at infinity.

\begin{proof}
(a) Near the horizon, $\rho$ is a smooth function of $s^2$, so $\varphi\in C^\infty(X)$ by Lemma~\ref{lem-parity}. For $\tau$-independent functions, the Laplacian of $\fg_S$ is $\Delta u=V_S^{-1}\div_{g_S}(V_S\nabla u)$, and since $V_S\,\dd\mu_{g_S}=\rho^2\dd\rho\,\dd\Omega$,
\[
  \Delta\left(F(\rho)\cos\vartheta\right)=\rho^{-2}\left((\rho^2fF')'-2F\right)\cos\vartheta,\qquad f=1-2/\rho .
\]
For $F=\rho-1$ we have $(\rho^2fF')'=(\rho^2-2\rho)'=2F$, and therefore $\Delta\varphi=0$. Commuting derivatives, we have $\div(\cL_{\dd u}\fg_S)=2\,\dd\Delta u+2\Ric(\dd u)$, and since $\fg_S$ is Ricci flat, we obtain $\div(\cL_{\dd\varphi}\fg_S)=0$. In the coordinates $y$, we have $\rho=R+1+\frac1{4R}$ with $R=|y|-\frac12$, so that
\[
  \varphi=y^3-\frac12\cos\vartheta+\frac{\cos\vartheta}{4|y|-2} .
\]
Since the Christoffel symbols of $\fg_S$ are $O(\rho^{-2})$ in these coordinates, we obtain the bounds on $\psi$, and $T=2\nabla^2\varphi\in C^{2,\alpha}_{-2}$. Furthermore, $\div(T)=0$ and $\mathrm D\Ein(T)=\cL_{\nabla\varphi}\Ein(\fg_S)=0$, so that $L_ST=0$, and $T\ne0$ since $T_{\tau\tau}=\nabla\varphi(V_S^2)=2\rho^{-2}f\cos\vartheta$.

(b) Let $k\in C^{2,\alpha}_\nu$ with $L_Sk=0$. By elliptic regularity and Lemma~\ref{lem-B2}, $k$ is smooth with $\nabla^jk=O(\rho^{\nu-j})$ for every $j$. As in Proposition~\ref{prop-kernel}, $\div(\cL_{\div(k)}\fg_S)=0$, and by part (a) of Lemma~\ref{lem-B9} we obtain $\div(k)=0$, so that $\mathrm D\Ein(k)=L_Sk=0$. We decompose $k=\sum_\ell k^{(\ell)}$ into spherical harmonic degrees, and the analysis of Section~\ref{ss-sds} applies on $(2,\infty)$ with $f=1-2/\rho$, without the cosmological term, and with decay at infinity in place of the cosmological horizon. In particular, $\mathcal V_\ell=-\ell(\ell+1)f\rho^{-2}-4\rho^{-4}$.

For $\ell\geq2$, the $1$-form $\xi_\ell$ of Lemma~\ref{lem-RW} is smooth across the horizon and $O(\rho^{1+\nu})$, and $\bar k=k^{(\ell)}-\cL_{\xi_\ell}\fg_S=O(\rho^\nu)$. Therefore $\bar B$ vanishes at $\rho=2$ and tends to $0$ at infinity, and since $\mathcal V_\ell<0$, the argument of Proposition~\ref{prop-lge2} shows that $\bar B=0$, that is, $k^{(\ell)}=\cL_{\xi_\ell}\fg_S$.

For $\ell=1$, the first order equation for $A$ in the proof of Proposition~\ref{prop-l1} becomes $\rho fA'+2A=0$, whose leading coefficient does not vanish on $(2,\infty)$, so the changes of gauge give all solutions, and $k^{(1)}=\cL_{\xi_1}\fg_S$ with $\xi_1$ smooth across the horizon. With $I=0$ arranged, combining the relations $a=\frac2\rho b-b'$ and $b=\rho fa-\frac12\rho^2J$, we obtain $\rho fb'=(2f-1)b-\frac12\rho^2J$, and since $J=O(\rho^\nu)$ and $\nu>-1$, this integrates to $b=\frac{\rho^2}{\rho-2}\left(c-\frac12\int_3^\rho J\right)=O(\rho^{2+\nu})$. By the equation, $b'=O(\rho^{1+\nu})$, and therefore $\xi_1=O(\rho^{1+\nu})$.

For $\ell=0$, the proof of Proposition~\ref{prop-l0} goes through with $3r^2-1$ replaced by $-1$ and $(rf)'=1-3r^2$ by $(\rho f)'=1$, and we obtain $k^{(0)}=c_1k_M+c_2k_V+\cL_{\xi_0}\fg_S$ with $\xi_0=a\,\dd\rho$. Here $k_M$ is the derivative of the Schwarzschild metrics with respect to their mass $\bar m$ at $\bar m=1$, $k_V=2V_S^2\dd\tau^2$, and $a=\rho J/(2f)=O(\rho^{1+\nu})$. The decay of $A=c_2-\frac{c_1}{\rho f}+\frac12f'a$ forces $c_2=0$, while \eqref{eq-fixedkappa} at $\rho=2$ gives $c_2=-c_1\partial_{\bar m}\log\kappa=c_1$, since $\kappa=1/(4\bar m)$. Therefore $c_1=c_2=0$, and $k^{(0)}=\cL_{\xi_0}\fg_S$.

In every case $k^{(\ell)}=\cL_{\xi_\ell}\fg_S$, with $\xi_\ell$ of degree $\ell$, smooth across the horizon and $O(\rho^{1+\nu})$, and $\div(\cL_{\xi_\ell}\fg_S)=\div(k^{(\ell)})=0$. By \eqref{eq-perturbdecay} and Lemma~\ref{lem-B6} with $\nu'=1+\nu<1$, we have $\xi_\ell=\xi_\ell^\infty+O(\rho^\nu)$ with $\xi_\ell^\infty$ a constant $1$-form. Since constant $1$-forms have degree $1$, for $\ell\ne1$ we obtain $\xi_\ell=O(\rho^\nu)$, and $\xi_\ell=0$ by Lemma~\ref{lem-B2} and part (b) of Lemma~\ref{lem-B9}. For $\ell=1$, axial symmetry implies that $\xi_1^\infty=c\,\dd y^3$, and the same argument applied to $\xi_1-c\,\dd\varphi$ shows that $\xi_1=c\,\dd\varphi$. We conclude that $k=cT$.
\end{proof}

\subsection{Uniform linear theory}\label{sec-linear} The linearisation at $\tilde\fg$ has an approximate kernel, spanned by the translations of the small black holes along the axis. In this section we show that it can be inverted with bounds independent of $m$ and $\zeta$ on the complement of this approximate kernel (Proposition~\ref{prop-uniform}). Let $\varphi$ and $T=2\nabla^2\varphi$ be as in Proposition~\ref{prop-schw}, written in the coordinates $y$ of the Schwarzschild model. In the coordinates $y=x_a/m_a$ and $\tau_S=V_a\tau/m_a$, we have $m_a^{-2}\fg^{(a)}_{\rm in}=\fg_S$. Let $\varphi_a(x)=m_a\varphi(x_a/m_a)$ and
\[
  T_a=2\nabla^2\varphi_a=\cL_{\dd\varphi_a}\fg^{(a)}_{\rm in},
\]
which in the rescaled coordinates is $m_aT$. Since $T\in C^{2,\alpha}_{-2}(S)$, we have
\begin{equation}\label{eq-Tm}
  |\nabla^jT_a|\leq C\,m\,|x_a|^{-2-j}\qquad\text{for }|x_a|\geq4m_a .
\end{equation}

We cut off $T_a$ to obtain the approximate kernel elements $\chi_{m,a}T_a$, where $\chi_{m,a}=\chi(|x_a|/(4m_a))$ is supported in $\{|x_a|<r_1\}$, on which $\tilde\fg=\fg^{(a)}_{\rm in}$. Their pairing with $T_a$ is determined by the constant
\[
  c_*=\int_S\chi(|y|/4)\,|T|^2_{\fg_S}\,V_S\dd\mu_{g_S}>0 ,
\]
which does not depend on $m$ or $\zeta$. By rescaling and \eqref{eq-Tm}, we obtain
\begin{equation}\label{eq-normalisation}
\begin{gathered}
  \int_{\mathcal M_{m,\zeta}}\ip{\chi_{m,a}T_a}{T_a}\,\tilde V\dd\mu_{\tilde g}=V_a\,c_*\,m_a,\qquad \|\chi_{m,a}T_a\|_{C^{0,\alpha}_{\nu-2}}\sim m^{1-\nu},\\
  \int_{\{|x_a|\leq\beta_0D\}}w_m^{\nu-2}|T_a|\,\tilde V\dd\mu_{\tilde g}\leq Cm^{\nu}.
\end{gathered}
\end{equation}

The following is the main linear estimate, for the linearisation $L_{\tilde\fg}$ of $\cN$ at $\tilde\fg$, with reference metric $\tilde\fg$.

\begin{proposition}\label{prop-uniform} There is $C>0$ such that for all sufficiently small $m$, all $\zeta\in\mathcal Z$ and every $f\in C^{0,\alpha}_{\nu-2}(\mathcal M_{m,\zeta})$, there are unique $u\in C^{2,\alpha}_\nu(\mathcal M_{m,\zeta})$ and $\lambda=(\lambda_a)\in\R^N$ with
\[
  \int_{\mathcal M_{m,\zeta}}\ip{u}{\chi_{m,a}T_a}\,\tilde V\dd\mu_{\tilde g}=0\ \ (a=1,\dots,N),\qquad L_{\tilde\fg}u=f+\sum_a\lambda_a\chi_{m,a}T_a,
\]
and $\|u\|_{C^{2,\alpha}_\nu}+\sum_a|\lambda_a|\,\|\chi_{m,a}T_a\|_{C^{0,\alpha}_{\nu-2}}\leq C\|f\|_{C^{0,\alpha}_{\nu-2}}$.
\end{proposition}

\begin{proof}
Every ball $B(x,w_m(x)/2)$, rescaled by $w_m(x)^{-1}$, is uniformly close to a ball in flat $\R^3$, to a region of the Schwarzschild model or to a region of $\fg_0$, where near the horizons we work on $X$. Therefore (BG) of Section~\ref{ss-weighted} holds uniformly, $L_{\tilde\fg}$ is uniformly elliptic by Lemma~\ref{lem-elliptic}, and by Lemma~\ref{lem-B2} we have
\begin{equation}\label{eq-schauder}
  \|u\|_{C^{2,\alpha}_\nu}\leq C\left(\|L_{\tilde\fg}u\|_{C^{0,\alpha}_{\nu-2}}+\sup w_m^{-\nu}|u|\right).
\end{equation}

To control $\lambda_a$, we pair the equation with $\eta_{1,a}T_a$, where $\eta_{1,a}=\chi(2|x_a|/r_1)$. On its support, we have $\tilde\fg=\fg^{(a)}_{\rm in}$ and $L_{\tilde\fg}=L^{(a)}_{\rm in}+3$, where $L^{(a)}_{\rm in}k=\mathrm D\Ein(k)-\frac12\cL_{\div(k)}\fg^{(a)}_{\rm in}$. The key point is that $L^{(a)}_{\rm in}T_a=0$ and that $L^{(a)}_{\rm in}$ is formally self-adjoint, which follows from the proof of Lemma~\ref{lem-selfadjoint}, applied to the functional $\int_{\mathcal M}R(\fg)\,V\dd\mu_g$ at the Ricci-flat metric $\fg^{(a)}_{\rm in}$. Since the supports of the $\eta_{1,b}$ are disjoint, we obtain
\[
  \lambda_aV_ac_*m_a=\int_{\mathcal M_{m,\zeta}}\left(-\ip{f}{\eta_{1,a}T_a}+\ip{u}{[L^{(a)}_{\rm in},\eta_{1,a}]T_a}+3\ip{u}{\eta_{1,a}T_a}\right)\,\tilde V\dd\mu_{\tilde g}.
\]
By \eqref{eq-Tm} and \eqref{eq-normalisation}, the right-hand side is at most $C\|f\|m^\nu+C\|u\|\left(mr_1^{\nu-1}+mr_1^{1+\nu}\right)$, and since $\|\chi_{m,a}T_a\|\sim m^{1-\nu}$,
\begin{equation}\label{eq-lambdabound}
  |\lambda_a|\,\|\chi_{m,a}T_a\|\leq C\|f\|+C\|u\|\left((m/r_1)^{1-\nu}+m^{1-\nu}r_1^{1+\nu}\right),
\end{equation}
where the factor multiplying $\|u\|$ tends to zero as $m\to0$.

We prove the estimate by a blow-up argument. If it fails, there are $m_n\to0$, $\zeta_n\to\zeta_\infty$ in $\mathcal Z$ and solutions with $\|u_n\|+\sum_a|\lambda_{a,n}|\|\chi_{m_n,a}T_a\|=1$ and $\|f_n\|\to0$. By \eqref{eq-lambdabound}, the terms with $\lambda$ tend to zero, so that $\|u_n\|\to1$ and $\|L_{\tilde\fg}u_n\|\to0$, and by \eqref{eq-schauder} there are points $x_n$ with $w_{m_n}(x_n)^{-\nu}|u_n(x_n)|\geq c>0$. Passing to a subsequence, we may assume that the black hole nearest to $x_n$ is $q_a$ for a fixed $a$. In each of the following cases we rescale so that the weight at $x_n$ becomes comparable to $1$, and pass to a non-zero limit in $C^2_{\rm loc}$.

If $w_{m_n}(x_n)$ is bounded below, the limit solves $Lu_\infty=0$ on $\mathcal M_0\setminus\{p_*\}$, with $|u_\infty|\leq C\operatorname{dist}(\cdot,p_*)^\nu$, and it is smooth across the horizons of $\fg_0$, since their surface gravities are fixed. This contradicts Proposition~\ref{prop-conical}.

If $w_{m_n}(x_n)\to0$ and $w_{m_n}(x_n)/m_n\to\infty$, the rescaled metrics converge to a flat metric, and the term $3k$ of $L_{\tilde\fg}$ is multiplied by $w_{m_n}(x_n)^2\to0$. If $w_{m_n}(x_n)/D_n\to\infty$, where $D_n=(m_n/K)^{1/3}$, we rescale by $\operatorname{dist}(x_n,p_*)$ about $p_*$, and all of the small black holes converge to the origin. If $w_{m_n}(x_n)/D_n$ stays bounded above and below, we rescale by $D_n$ about $p_*$, and by \eqref{eq-BaG0} and Lemma~\ref{lem-Ba} the black holes converge to the points of $\mathcal P=\{(0,0,\zeta_{\infty,a})\}_a$. If $w_{m_n}(x_n)/D_n\to0$, we rescale by $|x_a(x_n)|$ about $q_a$, so that the other black holes are at rescaled distance at least $cD_n/|x_a(x_n)|\to\infty$, while $\tilde\fg-\fg_{{\rm fl},a}=O(m/|x_a|+D|x_a|+|x_a|^2+m|x_a|^\nu)$, by \eqref{eq-Ginexp} and part (i) of Lemma~\ref{lem-Ba}. In each case the limit is a non-zero $\tilde u$ with $L_{\rm fl}\tilde u=0$ on $\R^3\setminus\mathcal P$ for a finite set $\mathcal P$ and $|\tilde u|\leq C\,d_{\mathcal P}^\nu$, which contradicts Lemma~\ref{lem-middle}.

If $w_{m_n}(x_n)/m_n$ is bounded, we rescale by $m_{a,n}$ about $q_a$, and $m_{a,n}/m_n\to\mu_a$. The metrics converge to $\fg_S$, with $\tau_S$ of period $8\pi$, and the term $3k$ of $L_{\tilde\fg}$ is multiplied by $m_{a,n}^2\to0$. The limit $\tilde u_\infty\ne0$ lies in $C^{2,\alpha}_\nu(S)$ and satisfies $L_S\tilde u_\infty=0$. It is orthogonal to $\chi(|y|/4)T$, since $\chi_{m,a}T_a$ has compact support in the rescaled coordinates. By part (b) of Proposition~\ref{prop-schw}, it is a multiple of $T$, and since $c_*>0$, it vanishes, which is a contradiction.

For existence, we fix $m$. The weight $w_m$ is then bounded above and below, so the weighted spaces are the spaces $C^{j,\alpha}(X)$, and $L_{\tilde\fg}$ has index zero by Lemma~\ref{lem-selfadjoint} and part (d) of Lemma~\ref{lem-B1}. Adding the $N$ parameters $\lambda_a$ and imposing the $N$ orthogonality conditions does not change the index, so $(u,\lambda)\mapsto L_{\tilde\fg}u-\sum_a\lambda_a\chi_{m,a}T_a$ has index zero, and since it is injective by the estimate, it is an isomorphism.
\end{proof}

\subsection{The Lyapunov--Schmidt reduction}\label{sec-projected} We now solve the equation $\cN(\tilde\fg+u)=0$ up to multiples of the approximate kernel elements $\chi_{m,a}T_a$, as in a Lyapunov--Schmidt reduction. We write $\cN(\tilde\fg+u)=E+L_{\tilde\fg}u+Q(u)$, with $E$ as in Proposition~\ref{prop-error}.

\begin{lemma}\label{lem-quadratic} There are $c_0,C>0$ such that if $\|u\|_{C^{2,\alpha}_\nu},\|u'\|_{C^{2,\alpha}_\nu}\leq c_0m^{|\nu|}$, then
\[
  \|Q(u)-Q(u')\|_{C^{0,\alpha}_{\nu-2}}\leq Cm^{-|\nu|}\left(\|u\|+\|u'\|\right)\|u-u'\| .
\]
\end{lemma}

\begin{proof}
The term $Q$ is a sum of terms of the form $u*\nabla^2u$, $\nabla u*\nabla u$ and $\Rm(\tilde\fg)*u*u$, with coefficients depending smoothly on $u$, where $\nabla$ and the contractions $*$ are those of $\tilde\fg$. Since $|\nabla^j\Rm(\tilde\fg)|\leq Cw_m^{-2-j}$, $|\nabla^ju|\leq\|u\|w_m^{\nu-j}$ and $w_m^\nu\leq m^\nu$, we obtain $w_m^{2-\nu}|Q(u)|\leq C\|u\|^2w_m^\nu\leq Cm^{-|\nu|}\|u\|^2$. The difference estimate and the H\"older part are proved in the same way.
\end{proof}

\begin{proposition}\label{prop-projected} There is $C_1>0$ such that for all sufficiently small $m$ and all $\zeta\in\mathcal Z$ there are unique $u=u_{m,\zeta}$ with $\|u\|_{C^{2,\alpha}_\nu}\leq C_1\varepsilon_m$ and $\lambda=\lambda(m,\zeta)\in\R^N$ such that
\[
  \cN(\tilde\fg+u)=\sum_a\lambda_a\chi_{m,a}T_a,\qquad \int_{\mathcal M_{m,\zeta}}\ip{u}{\chi_{m,a}T_a}\,\tilde V\dd\mu_{\tilde g}=0\ \ (a=1,\dots,N).
\]
The map $\zeta\mapsto\lambda(m,\zeta)$ is continuous on $\mathcal Z$.
\end{proposition}

\begin{proof}
We find $u$ as the fixed point of $u\mapsto\mathcal T\left(-E-Q(u)\right)$, where $\mathcal T$ is the linear map $f\mapsto u$ given by Proposition~\ref{prop-uniform}. Since $\mathcal T$ is bounded, $\|E\|\leq C\varepsilon_m$ by \eqref{eq-errornorm} and $m^{-|\nu|}\varepsilon_m\to0$, Lemma~\ref{lem-quadratic} shows that this map is a contraction of the ball $\{\|u\|\leq C_1\varepsilon_m\}$ for a suitable $C_1$ and $m$ sufficiently small.

For the continuity in $\zeta$ we fix $m$, so that the weighted norms are equivalent to those of $C^{j,\alpha}(X)$. The manifolds $\mathcal M_{m,\zeta}$, and with them the function spaces, depend on $\zeta$, so we first identify them by diffeomorphisms. For $\zeta'$ near $\zeta$ let $\Xi:\mathcal M_{m,\zeta}\to\mathcal M_{m,\zeta'}$ be an $O(2)$-equivariant diffeomorphism, depending smoothly on $\zeta'$, equal to the identity for $\zeta'=\zeta$ and away from the sets $U_a$, and equal to $x_a(\zeta')^{-1}\circ\operatorname{dil}_{c_a}\circ x_a(\zeta)$ on $\{|x_a|\leq r_1\}$, where $\operatorname{dil}_{c_a}$ is the dilation by $c_a=m_a(\zeta')/m_a(\zeta)$.

Here is where we use that the surface gravities, rather than the masses, are fixed. Since $V_a/m_a=4\kappa_a$ does not depend on $\zeta$, we have $\operatorname{dil}_{c_a}^*\fg_{\rm in}^{(a)}(\zeta')=c_a^2\fg_{\rm in}^{(a)}(\zeta)$ with the same $\tau$. Therefore $\Xi$ preserves the horizons and the periods of $\tau$, and pulling back by $\Xi$ identifies the spaces for $\zeta'$ with those for $\zeta$. Furthermore, $\Xi^*$ maps $\chi_{m,a}T_a(\zeta')$ to $c_a\chi_{m,a}T_a(\zeta)$, and it preserves the orthogonality conditions, because $\int\ip{k_1}{k_2}\,V\dd\mu_g$ is invariant under $\fg\mapsto c^2\fg$ with $\tau$ fixed. Away from the sets $\{|x_a|\leq r_1\}$ we have $\Xi^*\tilde\fg_{\zeta'}\to\tilde\fg_\zeta$ as $\zeta'\to\zeta$, since the construction depends smoothly on $\zeta$, using Proposition~\ref{prop-conical} for $\Theta_{a,1}$. It follows that the pulled-back contractions depend continuously on $\zeta'$, and so do their fixed points and $\lambda(m,\zeta')$.
\end{proof}

\subsection{The balancing formula}\label{sec-nonlinear} In this section we compute the coefficients $\lambda_a=\lambda_a(m,\zeta)$ of Proposition~\ref{prop-projected}. We show that $\lambda_a$ is, to leading order, a multiple of $\gamma_a$ (Proposition~\ref{prop-balance}), and that $\gamma_a$ is, up to a smaller error, a multiple of the derivative of the Newtonian potential $\widehat\Phi$ of Section~\ref{ss-NH} with respect to $\zeta_a$ (Lemma~\ref{lem-gamma}). The first statement comes from pairing the term $h_{{\rm lin},a}$ of $\fg^{\rm ext}_a$ with the translation $T_a$, and this pairing is computed by the following lemma on flat space.

\begin{lemma}\label{lem-flatforce} Let $\fg_{\rm fl}=V^2\dd\tau^2+g_{\R^3}$ with $V>0$ constant, and let $\widehat h$ be given by \eqref{eq-hhat} with $V_p=V$. Let $k$ be a $\tau$-independent symmetric $2$-tensor on $\R^3$ whose coefficients are affine functions of $x$, so that $\mathrm D\Ein(k)=0$, and let $\chi\in C^\infty_c(\R^3)$ be equal to $1$ near $0$. Then, for every $\tau$-independent $1$-form $Z$ which is smooth near the support of $\mathrm D\Ein(\chi k)$,
\[
  -\int_{\R^3}\ip{\mathrm D\Ein(\chi k)}{\cL_{\partial_3}\widehat h+\cL_Z\fg_{\rm fl}}\,V\dd^3x=-8\pi V^{-1}\,\partial_3k_{\tau\tau}(0),
\]
where the inner product and $\mathrm D\Ein$ are those of $\fg_{\rm fl}$.
\end{lemma}

\begin{proof}
The key to the argument is that $\mathrm D\Ein$ is formally self-adjoint and maps $\widehat h$, up to a change of gauge, to a multiple of the Dirac mass, so that the pairing reduces to a derivative of $k$ at $0$. A direct computation gives $\widehat h=\widehat h_{\rm iso}+\cL_{\widehat\xi}\fg_{\rm fl}$, where
\[
  \widehat h_{\rm iso}=\frac2{|x|}\left(-V^2\dd\tau^2+\delta_{ij}\dd x^i\dd x^j\right),\qquad \widehat\xi=-\frac12\dd|x| .
\]
The components of $\widehat h_{\rm iso}$ are multiples of $|x|^{-1}$, and using $\sum_i\partial_i^2|x|^{-1}=-4\pi\Dirac_0$, where $\Dirac_0$ is the Dirac mass at $0$ with respect to $\dd^3x$, one finds $\mathrm D\Ric(\widehat h_{\rm iso})_{\tau\tau}=-4\pi V^2\Dirac_0$, $\mathrm D\Ric(\widehat h_{\rm iso})_{ij}=4\pi\delta_{ij}\Dirac_0$ and $\mathrm DR(\widehat h_{\rm iso})=8\pi\Dirac_0$, while the mixed components vanish. That is, as distributions on $\R^3$,
\[
  \mathrm D\Ein(\widehat h_{\rm iso})=t_0\,\Dirac_0,\qquad t_0=-8\pi V^2\dd\tau^2 .
\]

Since $\mathrm D\Ein(k)=0$, the tensor $\mathrm D\Ein(\chi k)$ is compactly supported, and it vanishes near $0$. By the linearised Bianchi identity it is divergence free, and therefore by \eqref{eq-ibp} it pairs to zero with $\cL_Z\fg_{\rm fl}$, after modifying $Z$ away from the support of $\mathrm D\Ein(\chi k)$ so that it is smooth with compact support. Since $\partial_3$ is a coordinate vector field, $\cL_{\partial_3}$ differentiates the components, and we have $\cL_{\partial_3}\widehat h=\partial_3\widehat h_{\rm iso}+\cL_{\partial_3\widehat\xi}\fg_{\rm fl}$, where the second term also pairs to zero with $\mathrm D\Ein(\chi k)$. Furthermore, $\mathrm D\Ein(\partial_3\widehat h_{\rm iso})=\partial_3(t_0\Dirac_0)$. Since $\mathrm D\Ein$ is formally self-adjoint at $\fg_{\rm fl}$ and $\chi=1$ near $0$, we obtain
\[
  -V\int\ip{\mathrm D\Ein(\chi k)}{\partial_3\widehat h_{\rm iso}}\,\dd^3x=-V\int\ip{\chi k}{\partial_3(t_0\Dirac_0)}\,\dd^3x
  =V\,t_0^{\tau\tau}\,\partial_3k_{\tau\tau}(0),
\]
and $t_0^{\tau\tau}=-8\pi V^{-2}$.
\end{proof}

To apply Lemma~\ref{lem-flatforce}, we compare $T_a$ with the derivative of $m_a\widehat h_a$ along the axis. By part (a) of Proposition~\ref{prop-schw}, for $|x_a|\geq4m_a$, the gradient of $\varphi_a$ with respect to $\fg^{(a)}_{\rm in}$ is $\nabla\varphi_a=\partial_3+\psi_a$, where $\partial_3=\partial_{x^3}$ and $\psi_a$ is a vector field with $|\nabla^j\psi_a|\leq C(m/|x|)|x|^{-j}$. Expanding $T_a=\cL_{\dd\varphi_a}\fg^{(a)}_{\rm in}$ with the help of \eqref{eq-Ginexp}, we obtain
\begin{equation}\label{eq-Tfl}
  T_a=T_{\rm fl}+O\left(m^2|x|^{-3}\right),\qquad T_{\rm fl}=m_a\,\cL_{\partial_3}\widehat h_a+\cL_{\psi_a}\fg_{{\rm fl},a},\qquad\text{for }|x_a|\geq4m_a .
\end{equation}
Since $\varphi=(\rho-1)\cos\vartheta$ is odd under $y^3\mapsto-y^3$, the tensors $T_a$ and $T_{\rm fl}$ are $\mathcal R_a$-odd.

\begin{proposition}\label{prop-balance} Uniformly for $\zeta\in \mathcal Z$ and $a=1,\dots,N$,
\[
  c_*\,\lambda_a(m,\zeta)=-16\pi\,\gamma_a+O\left(m^{\frac25}\right).
\]
\end{proposition}

\begin{proof}
We pair the equation of Proposition~\ref{prop-projected} with $\eta_aT_a$, where $\eta_a=\chi(2|x_a|/(\beta_0D))$. We use a cut-off at scale $D$ rather than $r_1$ so that $\eta_a=1$ on the annulus $\mathcal A_a$, where the leading term is supported. The support of $\eta_a$ is contained in $U_a$ and contains that of $\chi_{m,a}$, and it is disjoint from the supports of $\chi_{m,b}$ for $b\ne a$. Using \eqref{eq-normalisation}, we obtain
\begin{equation}\label{eq-pairingid}
  \lambda_a\,V_a\,c_*\,m_a=\int_{\mathcal M_{m,\zeta}}\left(\ip{E}{\eta_aT_a}+\ip{L_{\tilde\fg}u}{\eta_aT_a}+\ip{Q(u)}{\eta_aT_a}\right)\,\tilde V\dd\mu_{\tilde g}.
\end{equation}
The leading term comes from the commutator term $E_{{\rm c},a}$ of Proposition~\ref{prop-error}, which is supported in $\mathcal A_a$, where $\eta_a=1$. We replace the inner product and the measure by those of $\fg_{{\rm fl},a}$, so that the measure is $V_a\dd^3x$, and replace $T_a$ by $T_{\rm fl}$ of \eqref{eq-Tfl}. The errors made by these replacements are bounded in the table below. In the resulting flat integral we use the decomposition of $e_{{\rm out},a}$, and here is where we use the reflection $\mathcal R_a$. The terms coming from $e_{{\rm in},a}$ and $e^{(2)}_a$ are $\mathcal R_a$-even, and $[\mathrm D\Ein,\chi_{1,a}]$ commutes with $\mathcal R_a$, so they pair to zero with $T_{\rm fl}$. The term from $h_{{\rm lin},a}=2V_a^2\gamma_ax^3\dd\tau^2$ is, since $\mathrm D\Ein(h_{{\rm lin},a})=0$,
\[
  -\int\ip{\mathrm D\Ein(\chi_{1,a}h_{{\rm lin},a})}{T_{\rm fl}}\,V_a\dd^3x=-8\pi m_aV_a^{-1}\cdot2V_a^2\gamma_a=-16\pi V_am_a\gamma_a
\]
by Lemma~\ref{lem-flatforce}, applied to $T_{\rm fl}/m_a$ with $Z=\psi_a/m_a$. The remaining contributions to \eqref{eq-pairingid} are bounded as follows, up to constants independent of $m$ and $\zeta$, where $\varepsilon_m=m^{\frac{11}{15}+\frac25|\nu|}$ is the bound on $\|u\|$ from Proposition~\ref{prop-projected}.
\begin{center}
\renewcommand{\arraystretch}{1.15}
\begin{tabular}{@{}ll@{}}
\hline
Contribution & Bound \\
\hline
$Q(u)$, and the difference between $L_{\tilde\fg}^*$ and $L_{\tilde\fg}$ & $m^{-2|\nu|}\varepsilon_m^2=m^{\frac{22}{15}-\frac65|\nu|}$ \\
$3\eta_aT_a$, and $\eta_a(L_{\tilde\fg}-L_{\fg^{(a)}_{\rm in}})T_a$ & $\varepsilon_mm^{\frac43-\frac25|\nu|}=m^{\frac{31}{15}}$ \\
$[L_{\tilde\fg},\eta_a]T_a$ & $\varepsilon_mmD^{\nu-1}\leq m^{\frac75+\frac1{15}|\nu|}$ \\
$E_{{\rm in},a}$ & $m^2$ \\
Replacing the pairing by the flat one, and $T_a$ by $T_{\rm fl}$ & $m^{\frac{29}{15}}$ \\
$e^{(3)}_a$ & $mr_1^2D^{-1}\leq m^{\frac{22}{15}}$ \\
$m_a^{(0)}\Theta_{a,1}$ & $m^2r_1^{\nu-1}=m^{\frac85-\frac25|\nu|}$ \\
$e_{{\rm mis},a}$ & $m^{\frac83}r_1^{-2}=m^{\frac{28}{15}}$ \\
$E_{{\rm Q},a}$ & $m^{\frac95}$ \\
$E_{\rm out}$ & $m^{\frac85-\frac25|\nu|}$ \\
\hline
\end{tabular}
\end{center}
The bounds are proved in Appendix~\ref{app-force}, and since $|\nu|<\frac1{20}$, every bound is $O(m^{7/5})$. Collecting the terms, we obtain $\lambda_aV_ac_*m_a=-16\pi V_am_a\gamma_a+O(m^{7/5})$, and dividing by $V_am_a\geq cm$ proves the proposition.
\end{proof}

We now relate $\gamma_a$ to the positions of the black holes, through the function $\widehat\Phi$ of Section~\ref{ss-NH}.

\begin{lemma}\label{lem-gamma} Uniformly for $\zeta\in\mathcal Z$ and $a=1,\dots,N$, we have $\gamma_a=KD\,\widehat F_a(\zeta)+O(m^{\frac23-\frac{|\nu|}3})$, where
\[
  \widehat F_a(\zeta)=\frac1{\mu_a}\frac{\partial\widehat\Phi}{\partial\zeta_a}
  =-\zeta_a+\sum_{b\ne a}\mu_b\,\frac{\operatorname{sgn}(\zeta_a-\zeta_b)}{(\zeta_a-\zeta_b)^2}.
\]
\end{lemma}

\begin{proof}
On $U_a$, we have $\log V^{\rm ext}_a=\log V_0+\frac12\log\left(1+V_0^{-2}\sum_{b\ne a}m_b^{(0)}(\Theta_b)_{\tau\tau}\right)$, where the sum is $O(m/D)$ and its gradient is $O(m/D^2)$. Since $|g^{\rm ext}_a-g_0|\leq Cm/D$ at $q_a$, we have $\partial_{x^3}=(1+O(m/D))\partial_z$ there. The axis is a $g_0$-geodesic through $q_b$, so on the axis $(\widehat h^{(0)}_b)_{\tau\tau}=-2V_0(q_b)^2|z-z_b|^{-1}$. Using \eqref{eq-kdef}, $|\partial_zV_0|\leq CD$ near $p_*$ and $|\nabla\Theta_{b,1}|\leq CD^{\nu-1}$ on $U_a$, we obtain
\begin{align*}
  \gamma_a&=\left(1+O(m/D)\right)\left(-Kz_a+\sum_{b\ne a}m_b^{(0)}\frac{V_0(q_b)^2}{V_0(q_a)^2}\,\frac{\operatorname{sgn}(z_a-z_b)}{(z_a-z_b)^2}\right)\\
  &\qquad+O\left(D^2+m+mD^{\nu-1}+m^2D^{-3}\right).
\end{align*}
The term $-Kz_a$ comes from $V_0$, and the sum from the terms $m_b^{(0)}(\Theta_b)_{\tau\tau}$, $b\ne a$. It remains to insert Lemma~\ref{lem-Ba}~(ii), $V_0(q_b)/V_0(q_a)=1+O(D^2)$, $z_a=D\zeta_a$ and $m/D^2=KD$. The bracket is $O(D)$, so the prefactor $1+O(m/D)$ and the corrections from Lemma~\ref{lem-Ba}~(ii) contribute $O(m)$, and the largest error is $mD^{\nu-1}=K^{\frac{1-\nu}3}m^{\frac{2+\nu}3}=O(m^{\frac23-\frac{|\nu|}3})$.
\end{proof}

\begin{remark}\label{rem-newton} By Proposition~\ref{prop-balance} and Lemma~\ref{lem-gamma}, we have $c_*\lambda_a=-16\pi KD\,\widehat F_a(\zeta)+O(m^{2/5})$, where the leading term is of order $m^{1/3}$. That is, to leading order the obstruction $\lambda_a$ is a negative multiple of $\mu_a^{-1}\partial\widehat\Phi/\partial\zeta_a$, and the vanishing of these derivatives for all $a$ is the condition of Section~\ref{ss-NH} for Newtonian point masses in the potential $\log V_0$ to be in equilibrium. In this sense, the heuristic used in \cite{DGSW} to place the black holes in the numerical solutions is the leading order term of the balancing formula.
\end{remark}

\begin{remark}\label{rem-general} We expect the same ideas to give more general static solutions. For example, placing small black holes of equal mass at the vertices of a regular polygon of the appropriate size, centred at the centre of de~Sitter space, should give further solutions, with the axial symmetry used here replaced by a dihedral symmetry. However, we do not pursue this further here.
\end{remark}

\subsection{Proof of Theorem~\ref{thm-props}}\label{ss-proof}
\begin{proof}[Proof] By Proposition~\ref{prop-balance} and Lemma~\ref{lem-gamma}, the coefficients $\lambda_a(m,\zeta)$ are multiples of $\widehat F_a(\zeta)$ up to a smaller error, and we find a zero of $\lambda(m,\cdot)$ near the zero $\zeta^*$ of $\widehat F$ using Brouwer's fixed point theorem. To this end, we use on $\R^N$ the inner product and norm
\[
  \langle v,w\rangle_\mu=\sum_a\mu_av_aw_a,\qquad |v|_\mu^2=\langle v,v\rangle_\mu,
\]
for which $\langle\widehat F(\zeta),w\rangle_\mu=\nabla\widehat\Phi(\zeta)\cdot w$. Let $F_m(\zeta)=-c_*\lambda(m,\zeta)/(16\pi KD)$. By Propositions~\ref{prop-projected} and~\ref{prop-balance} and Lemma~\ref{lem-gamma}, $F_m$ is continuous on $\mathcal Z$ and
\begin{equation}\label{eq-Fm}
  \sup_{\mathcal Z}|F_m-\widehat F|_\mu\leq C\left(m^{\frac25}D^{-1}+m^{\frac13-\frac{|\nu|}3}\right)\leq Cm^{\frac1{15}}.
\end{equation}
Since $\widehat F(\zeta^*)=0$, $\mathcal C$ is convex and $\Hess\widehat\Phi\leq-\operatorname{diag}(\mu)$ (Lemma~\ref{lem-moulton}), we have $\langle\widehat F(\zeta),\zeta-\zeta^*\rangle_\mu\leq-|\zeta-\zeta^*|_\mu^2$, and therefore
\[
  \langle F_m(\zeta),\zeta-\zeta^*\rangle_\mu\leq-|\zeta-\zeta^*|_\mu\left(|\zeta-\zeta^*|_\mu-Cm^{\frac1{15}}\right),
\]
with $C$ the constant of \eqref{eq-Fm}. In particular, $\langle F_m(\zeta),\zeta-\zeta^*\rangle_\mu<0$ on the boundary of the ball $\mathcal Z_m=\{|\zeta-\zeta^*|_\mu\leq2Cm^{1/15}\}$, which lies in $\mathcal Z$ for $m$ sufficiently small. If $F_m$ had no zero in $\mathcal Z_m$, then by Brouwer's theorem the map $\zeta\mapsto\zeta^*+2Cm^{1/15}F_m(\zeta)/|F_m(\zeta)|_\mu$ from $\mathcal Z_m$ to $\partial\mathcal Z_m$ would have a fixed point $\zeta_0$, at which $\langle F_m(\zeta_0),\zeta_0-\zeta^*\rangle_\mu>0$, which is impossible. Therefore $\lambda(m,\zeta_m)=0$ for some $\zeta_m\in\mathcal Z_m$.

Let $\fg=\tilde\fg+u_{m,\zeta_m}=V_m^2\dd\tau^2+g_m$, so that $\cN(\fg)=0$. Since $|u|_{\tilde\fg}\leq\|u\|w_m^\nu\leq C\varepsilon_mm^\nu\to0$, Proposition~\ref{prop-gaugevanish} shows that $(\mathcal M_m,g_m,V_m)$, with $\mathcal M_m=\mathcal M_{m,\zeta_m}$, is a regular static initial data set with the surface gravities of $\tilde\fg$. This proves (iii), and (i) holds since $\mathcal M_m$ is $\mathcal M_0$ with $N$ small balls removed.

On a compact subset $\mathcal K$ of $\mathcal M_0\setminus\{p_*\}$, we have $\fg-\fg_0=\sum_am_a^{(0)}\Theta_a+u$, and $\|u\|_{C^{2,\alpha}(\mathcal K)}\leq C\varepsilon_m$, with the norms on $X$ near the horizons. Near $H_a$, in the coordinates $y=x_a/m_a$ and $\tau_S=V_a\tau/m_a$, we have $m_a^{-2}\fg=\fg_S+m_a^{-2}u$ and $|\nabla^j_y(m_a^{-2}u)|\leq C\varepsilon_mm^\nu(1+|y|)^{\nu-j}$. Therefore $m_a^{-2}\fg\to\fg_S$ on compact sets, in every $C^k$ by elliptic regularity. Since $m_a/m\to\mu_a$ and $q_a(\zeta_m)\to p_*$, this proves (ii).
\end{proof}

\subsection{Solutions with the same surface gravities}\label{ss-orderings} For distinct mass ratios, reordering the small black holes along the axis does not change the surface gravities, and in this section we show that it does change the solution. Here two regular static initial data sets are isometric if there is an isometry between them which carries one static potential to a constant multiple of the other.

\begin{proposition}\label{prop-orderings} Let $\fg_0$ be de~Sitter space, let $N\geq3$, and let $\mu_1,\dots,\mu_N>0$ be distinct. For each ordering of $\mu_1,\dots,\mu_N$, let $(\mathcal M_m,g_m,V_m)$ be the solution of Theorem~\ref{thm-props} with the mass ratios in that order. For $m$ sufficiently small, these solutions have the same surface gravities, and the solutions for two orderings are isometric only if the orderings agree or one is the reverse of the other. In particular, there are at least $N!/2$ pairwise non-isometric solutions with the same surface gravities.
\end{proposition}

\begin{proof}
The key to the argument is that the surface gravities determine which horizon is which, while the distances between the horizons determine their order along the axis. By part (iii) of Theorem~\ref{thm-props}, for every ordering the cosmological horizon has surface gravity $1$ and the small horizons have surface gravities $1/(4\mu_jm)$, $j=1,\dots,N$. Since the $\mu_j$ are distinct, we may write $H_j$ for the small horizon with surface gravity $1/(4\mu_jm)$. An isometry carrying the static potential of one solution to $c$ times that of another maps the cosmological horizon, which is the only horizon whose area does not tend to zero, to itself, and comparing surface gravities there gives $c=1$. It therefore maps each $H_j$ to $H_j$, and preserves the distances between the horizons.

For a given ordering, let $a(j)$ be the position of $\mu_j$ in it. Then $H_j$ lies near the point of the axis with $z=D\zeta_{a(j)}$, where $\zeta=\zeta_m$ converges to the critical point $\zeta^*$ of Lemma~\ref{lem-moulton} for the reordered mass ratios. We claim that
\begin{equation}\label{eq-distasym}
  D^{-1}\operatorname{dist}_{g_m}(H_j,H_k)\to\left|\zeta^*_{a(j)}-\zeta^*_{a(k)}\right|\qquad(m\to0).
\end{equation}
Indeed, for $R$ large the construction gives $|g_m-g_0|_{g_0}\leq C/R+o(1)$ outside the $g_0$-balls of radius $Rm$ about the points $q_a$, while these balls have $g_m$-diameter $O(Rm)=o(D)$. Comparing the lengths of curves from $H_j$ to $H_k$ with respect to $g_m$ and $g_0$, and letting first $m\to0$ and then $R\to\infty$, we obtain \eqref{eq-distasym}.

Now suppose that the solutions for two orderings are isometric for a sequence $m\to0$, and write $a'$ and $\zeta^{*\prime}$ for the second ordering. By \eqref{eq-distasym}, the points $x_j=\zeta^*_{a(j)}$ and $x'_j=\zeta^{*\prime}_{a'(j)}$ of $\R$ have the same pairwise distances, so they differ by a translation or a reflection of $\R$. Since $\zeta^*$ and $\zeta^{*\prime}$ lie in $\mathcal C$, the points $x_j$ are arranged along $\R$ in the first ordering, and the points $x'_j$ in the second. Therefore the two orderings agree or one is the reverse of the other. Since there are finitely many orderings, this holds for all $m$ sufficiently small.
\end{proof}

\subsection{The hypotheses of the uniqueness theorems} In this section we show that the solutions of Theorem~\ref{thm-SdS} do not satisfy the hypotheses of the uniqueness theorems of \cite{LR,BCM}. The theorem of \cite{LR} assumes that the level set on which $V$ attains its maximum is a regular surface. That of \cite{BCM} assumes that the set $\mathrm{MAX}(V)=\{V=\max V\}$ separates $\mathcal M$ into an inner and an outer region, which moreover have the same virtual mass in the sense of \cite{BCM}. For Schwarzschild--de~Sitter, $\mathrm{MAX}(V_0)$ is the sphere $\{r=r_s\}$, $r_s=M^{1/3}$, which separates the two horizons. After the small black holes are glued in, this is no longer the case.

\begin{proposition}\label{prop-maxV} Let $(\mathcal M_m,g_m,V_m)$ be the solutions of Theorem~\ref{thm-props} with $\fg_0$ Schwarzschild--de~Sitter. For $m$ small, $\mathcal M_m\setminus\mathrm{MAX}(V_m)$ is connected, and $\mathrm{MAX}(V_m)$ contains no closed surface.
\end{proposition}

\begin{proof}
We show that $V_m$ is strictly smaller than its maximum on a neighbourhood $\mathcal B_1$ of $p_*$ containing the small horizons, and outside a thin shell about $\{r=r_s\}$. The set $\mathrm{MAX}(V_m)$ therefore lies in the shell with $\mathcal B_1$ removed, whose complement is connected. Let $\bar V=V_0(r_s)=\max V_0$ and $V_{\max}=\max V_m$, and write $V_m^2\dd\tau^2+g_m=\tilde\fg+u$ as in the proof of Theorem~\ref{thm-props}, so that $|u|\leq C\varepsilon_mw_m^\nu$, and recall that $\varepsilon_m=m^{\frac{11}{15}+\frac25|\nu|}$. Away from $p_*$, we have $V_m=V_0+O(m+\varepsilon_m)$, and evaluating at a point of $\{r=r_s\}$ far from $p_*$, we see that $V_{\max}\geq\bar V-C\varepsilon_m$.

Let $\mathcal B_1=\{\operatorname{dist}_{g_0}(\cdot,p_*)\leq m^{3/10}\}\cap\mathcal M_m$. Since $D/m^{3/10}\to0$, the set $\mathcal B_1$ contains all of the small horizons for $m$ small. We claim that $V_m\leq\bar V-cm^{7/10}$ on $\mathcal B_1$. On $\{|x_a|\leq r_1\}$, we have $\tilde\fg=\fg^{(a)}_{\rm in}$, whose static potential is at most $V_a(1-m_a/(2|x_a|))$, and $V_a\leq\bar V$, since the terms $m_b^{(0)}(\Theta_b)_{\tau\tau}$, $b\ne a$, are negative at $q_a$. Since $\varepsilon_m|x_a|^{1+\nu}\leq\varepsilon_mr_1^{1+\nu}=o(m)$, we obtain $V_m\leq\bar V-cm/r_1$ there. On the rest of $\mathcal B_1$,
\[
  \tilde V^2\leq V_0^2-c\sum_b\frac{m}{d_b}+Cm\sum_bd_b^\nu ,
\]
by the definition of $\fg_{\rm out}$ and the bound on $\Theta_{b,1}$ in Lemma~\ref{lem-Green}, and on the annuli $\mathcal A_a$ the potential of $\tilde\fg$ is a convex combination of the two bounds. There $r_1\leq 2d_b\leq4m^{3/10}$ for all $b$, so that $\sum_bm/d_b\geq cm^{7/10}$, while $mr_1^\nu+\varepsilon_mr_1^\nu\leq Cm^{11/15}=o(m^{7/10})$. This proves the claim, and since $\varepsilon_m=o(m^{7/10})$, we obtain $V_m<V_{\max}$ on $\mathcal B_1$.

Outside $\mathcal B_1$, we have $d_b\geq m^{3/10}/2$ for all $b$, so that $V_m\leq V_0+C(m+\varepsilon_m)m^{3\nu/10}\leq V_0+Cm^{11/15}$. Since $V_0\leq\bar V-c(r-r_s)^2$ on $\mathcal M_0$, it follows that $V_m<V_{\max}$ outside $\mathcal B_1$ wherever $|r-r_s|\geq Cm^{11/30}$, for $C$ sufficiently large. In particular, $\mathrm{MAX}(V_m)$ is contained in $\mathcal O=\{|r-r_s|<Cm^{11/30}\}\setminus\mathcal B_1$. The complement $\mathcal M_m\setminus\mathcal O$ consists of $\mathcal B_1$ and the regions $\{r-r_s\leq-Cm^{11/30}\}$ and $\{r-r_s\geq Cm^{11/30}\}$ with the small balls removed. Each of these is connected, and $\mathcal B_1$ meets the other two because $m^{11/30}/m^{3/10}\to0$. Therefore $\mathcal M_m\setminus\mathcal O$ is connected, and it contains all of the horizons.

Suppose that $\mathcal M_m\setminus\mathrm{MAX}(V_m)$ were disconnected. It would then have a component $\mathcal U\subset\mathcal O$, with $\partial\mathcal U\subset\mathrm{MAX}(V_m)$. On $\mathcal U$, we have $\Delta V_m=-3V_m<0$, so $V_m$ is superharmonic, and by the maximum principle $V_m\geq V_{\max}$ on $\mathcal U$. That is, $V_m\equiv V_{\max}$ on $\mathcal U$, which contradicts $\Delta V_m\ne0$. Finally, suppose that $\mathrm{MAX}(V_m)$ contains a closed surface $\Sigma$. Since $H_1(\mathcal M_m)=0$, the surface $\Sigma$ separates $\mathcal M_m$, and since $V_m$ is not constant on any open set, both sides of $\Sigma$ contain points of $\mathcal M_m\setminus\mathrm{MAX}(V_m)$, which would then be disconnected.
\end{proof}

\appendix

\section{Analytic tools}\label{app-analysis} The facts below are standard, and we only adapt them to the horizons and to the measure $V\dd\mu_g$. The symbol of Lemma~\ref{lem-elliptic} is invertible but not positive definite, so we use the interior Schauder and $L^2$ estimates of \cite{ADN,Morrey}, which only require an invertible symbol, and elliptic regularity for distributional solutions \cite{HormanderIII}.

\subsection{Elliptic theory on the closed manifold $X$}\label{ss-compact} Let $(\tilde g,\tilde V)$ be an axially symmetric pair on $\mathcal M$ with non-degenerate horizons, such as one of the backgrounds or, for fixed $m$, the approximate solution \eqref{eq-Gtilde}. We use a finite atlas of charts of $\mathcal M\setminus\partial\mathcal M$ and, near each horizon, of $X$ with $\tau$ of period $2\pi/\kappa_H$, in which the circle acts by rotations, together with an invariant partition of unity. The spaces $H^j(X)$ are defined like $C^{j,\alpha}(X)$, and $L^2$-orthogonality and formal adjoints refer to $\int_{\mathcal M}\ip{k_1}{k_2}\,\tilde V\dd\mu_{\tilde g}$.

\begin{lemma}\label{lem-B1} Let $P$ be a second order operator on symmetric $2$-tensors, or $1$-forms, which commutes with the symmetries and in each chart is the restriction to invariant tensors of an elliptic operator with smooth coefficients, and let $P^*$ be its formal adjoint.
\begin{enumerate}[(a)]
\item $\|u\|_{C^{2,\alpha}(X)}\leq C(\|Pu\|_{C^{0,\alpha}(X)}+\|u\|_{C^0})$ and $\|u\|_{H^2(X)}\leq C(\|Pu\|_{L^2}+\|u\|_{L^2})$.
\item $P:C^{2,\alpha}(X)\to C^{0,\alpha}(X)$ and $P:H^2(X)\to L^2$ are Fredholm, with the same kernel, which consists of smooth tensors. In both cases the range is the $L^2$-orthogonal complement of $\ker P^*$, and $\ker P^*\subset C^\infty(X)$.
\item If $P$ is formally self-adjoint, both operators have index zero.
\item If $P-P_1$ is of order zero with smooth coefficients, for some formally self-adjoint $P_1$ as in (c), then $P$ has index zero.
\end{enumerate}
\end{lemma}

\begin{proof}
In an interior chart, $P$ is an elliptic system on $\mathcal M\setminus\partial\mathcal M$, since its symbol at $\xi\in T^*\mathcal M$ is the $4$-dimensional symbol at $(\xi,0)$, and near a horizon it is the restriction of an elliptic system on $X$. Therefore (a) follows from the interior estimates of \cite{ADN,Morrey} on nested charts, summed with the partition of unity. By (a) and the compact embeddings, the kernels are finite dimensional and the ranges are closed. If $f\in L^2$ is orthogonal to $P(H^2(X))$, then $\int\ip f{Pv}=0$ for every smooth test tensor $v$ supported in a chart, invariant or not, since averaging $v$ over the symmetries does not change the integral. That is, $P^*f=0$ in the sense of distributions on $X$, and $f$ is smooth by elliptic regularity. The converse inclusion follows from \eqref{eq-ibp}, and regularity shows that the two kernels coincide and that a H\"older function orthogonal to $\ker P^*$ is in the H\"older range. This proves (b), and (c) follows since $\dim\operatorname{coker}P=\dim\ker P^*$. For (d), $P-P_1$ factors through a compact embedding, and the index is invariant under compact perturbations.
\end{proof}

Lemma~\ref{lem-B1} applies to $L$ at the backgrounds, to $\omega\mapsto\div(\cL_\omega\fg_0)$ on $1$-forms, and to $L_{\tilde\fg}$ on $\mathcal M_{m,\zeta}$ for fixed $m$. In the last case, (d) applies with $P_1=\frac12(L_{\tilde\fg}+L_{\tilde\fg}^*)$, by Lemma~\ref{lem-selfadjoint}. If $\ker P=0$ in (c) or (d), then $P$ is an isomorphism.

\subsection{Weighted H\"older spaces and the weighted Schauder estimate}\label{ss-weighted} Let $\mathcal Y$ be one of the $3$-manifolds $\mathcal M_0\setminus\{p\}$, the Schwarzschild model $S$, $\R^3\setminus\mathcal P$ with $\mathcal P$ finite, or $\mathcal M_{m,\zeta}$, with a pair $(g,V)$ with non-degenerate horizons, $\fg=V^2\dd\tau^2+g$, and a weight $w>0$. For $x\in\mathcal Y$ let $B_x=B(x,w(x)/2)$ and $B^+_x=B(x,\frac34w(x))$. All of our weights are Lipschitz with constant close to $1$, so $\frac15w(x)\leq w\leq2w(x)$ on $B^+_x$, and the norm \eqref{eq-weightednorm} is equivalent to
\[
  \|u\|_{C^{k,\alpha}_\nu}=\sup_{x}w(x)^{-\nu}\left(\sum_{j\leq k}w(x)^j\sup_{B_x}|\nabla^ju|+w(x)^{k+\alpha}[\nabla^ku]_{\alpha,B_x}\right).
\]
We use the following bounded geometry condition at scale $w$.
\begin{itemize}
\item[(BG)] There is $C>0$ such that, for each $x$, the rescaled metric $w(x)^{-2}\fg$ has coefficients bounded by $C$ in $C^3$, and is $C$-equivalent to the Euclidean metric, in coordinates of the following kind. If $\operatorname{dist}(x,\partial\mathcal Y)\geq w(x)$, they are coordinates on $B^+_x$, mapping it to a ball of radius $\frac34$, together with $V(x)\tau/w(x)$. Otherwise they are coordinates on the part of $X$ lying over $B^+_x$, rescaled by $w(x)$, in which the circle acts by rotations.
\end{itemize}
Note that (BG) holds near a point $p$ with $w=\operatorname{dist}(\cdot,p)$ and normal coordinates, at an asymptotically flat end with $w=\rho$, and near a horizon because $\fg$ is a smooth metric on $X$ across it. On the glued manifolds it holds uniformly in the parameters (see the proof of Proposition~\ref{prop-uniform}).

\begin{lemma}[Weighted Schauder estimate]\label{lem-B2} Assume (BG), and let $P$ be a second order operator on symmetric $2$-tensors or on $1$-forms such that, for every $x$, the rescaled operator $w(x)^2P$ in the coordinates of (BG) has coefficients bounded in $C^{1}$ and is elliptic with uniform bounds. Then, for all $\nu\in\R$,
\[
  \|u\|_{C^{2,\alpha}_\nu}\leq C\left(\|Pu\|_{C^{0,\alpha}_{\nu-2}}+\sup_{\mathcal Y}w^{-\nu}|u|\right).
\]
\end{lemma}

\begin{proof}
We apply the interior Schauder estimate on the rescaled balls $B_x\subset B^+_x$, of radii $\frac12$ and $\frac34$, multiply by $w(x)^{-\nu}$ and use $w\sim w(x)$ on $B^+_x$. The H\"older seminorm of $Pu$ on $B^+_x$ is estimated by covering $B^+_x$ with boundedly many balls $B_{x'}$. Taking the supremum over $x$, we obtain the claim.
\end{proof}

\subsection{The flat model}\label{ss-flat} Let $P_0$ be either $L_{\rm fl}$ of Section~\ref{ss-models}, acting on symmetric $2$-tensors on $\R^3\times S^1$, or $\omega\mapsto\div(\cL_\omega\fg_{\rm fl})=\Delta\omega+\nabla\div(\omega)$, acting on $1$-forms on $\R^3$. In both cases $P_0$ is a constant coefficient second order system on $\R^3$ without lower order terms, and its symbol $\sigma(\xi)$ is symmetric and invertible for $\xi\ne0$. For $L_{\rm fl}$, this is Lemma~\ref{lem-elliptic} at $(\xi,0)$, and for the operator on $1$-forms we have $\sigma(\xi)_{ij}=-(|\xi|^2\delta_{ij}+\xi_i\xi_j)$. For the following lemmas, compare \cite{Bartnik86,LM}.

\begin{lemma}[Fundamental solution]\label{lem-B3} There is a matrix-valued $\mathcal G\in C^\infty(\R^3\setminus\{0\})$, homogeneous of degree $-1$ and even, with $P_0\mathcal G=\Dirac_0\,\mathrm{Id}$ in $\mathcal D'(\R^3)$, where $\mathrm{Id}$ is the identity matrix. In particular, $|\nabla^j\mathcal G(y)|\leq C_j|y|^{-1-j}$.
\end{lemma}

\begin{proof}
The matrix $\sigma(\xi)^{-1}$ is smooth on $\R^3\setminus\{0\}$, even, homogeneous of degree $-2$ and locally integrable. Its inverse Fourier transform $\mathcal G$ is even, homogeneous of degree $-1$ and smooth away from $0$ (Theorem~7.1.18 of \cite{Hormander}), and $\widehat{P_0\mathcal G}=\sigma\sigma^{-1}=\mathrm{Id}$.
\end{proof}

\begin{lemma}[Convolution estimate]\label{lem-B4} Let $|F(y)|\leq A(1+|y|)^{\nu-2}$ for some $\nu\in(-1,0)$, and let $u=\mathcal G*F$. Then $u$ is well defined, $|u(x)|\leq CA(1+|x|)^{\nu}$, and $P_0u=F$ in $\mathcal D'(\R^3)$. If in addition $F\in C^{0,\alpha}_{\rm loc}$, then $u\in C^{2,\alpha}_{\rm loc}$.
\end{lemma}

\begin{proof}
For $|x|\geq1$, splitting the integral into the regions $|y|<|x|/2$, $|x|/2\leq|y|\leq2|x|$ and $|y|>2|x|$, and using $|\mathcal G(z)|\leq C|z|^{-1}$, we obtain the bound $C|x|^\nu$. Here $\nu>-1$ is used in the first region and $\nu<0$ in the last. The convolution converges absolutely, so $P_0(\mathcal G*F)=(P_0\mathcal G)*F=F$, and the regularity follows from elliptic regularity.
\end{proof}

\begin{lemma}[Liouville theorem and removable singularities]\label{lem-B5}
\begin{enumerate}[(a)]
\item If $u\in\mathcal S'(\R^3)$ and $P_0u=0$, then $u$ is a polynomial. In particular, a solution with $|u(y)|\leq C(1+|y|)^s$ is a polynomial of degree at most $s$, and it vanishes if $s<0$.
\item Let $P$ be a second order elliptic system with smooth coefficients on an open set $\mathcal U\subset\R^3$, let $p\in\mathcal U$, and let $u\in C^2(\mathcal U\setminus\{p\})$ satisfy $Pu=f$ on $\mathcal U\setminus\{p\}$, with $f\in C^{0,\alpha}(\mathcal U)$ and $|u(y)|\leq C|y-p|^\nu$ for some $\nu>-1$. Then $u$ extends to a $C^{2,\alpha}$ solution on $\mathcal U$.
\end{enumerate}
\end{lemma}

\begin{proof}
(a) Taking Fourier transforms, we have $\sigma(\xi)\widehat u=0$, so $\widehat u$ is supported at $0$ and $u$ is a polynomial.

(b) Since $\nu>-1$, the function $u$ is locally integrable. Let $\eta_\varepsilon(y)=\eta(|y-p|/\varepsilon)$, with $\eta=0$ on $[0,1]$ and $\eta=1$ on $[2,\infty)$. For $v\in C^\infty_c(\mathcal U)$ we have $\int u\,P^t(\eta_\varepsilon v)=\int f\eta_\varepsilon v$, where $P^t$ is the formal transpose of $P$. The difference $P^t(\eta_\varepsilon v)-\eta_\varepsilon P^tv$ is $O(\varepsilon^{-2})$ on $\{\varepsilon\leq|y-p|\leq2\varepsilon\}$ and vanishes elsewhere, so its pairing with $u$ is $O(\varepsilon^{1+\nu})$. Letting $\varepsilon\to0$, we obtain $Pu=f$ in $\mathcal D'(\mathcal U)$, and $u\in C^{2,\alpha}$ by elliptic regularity.
\end{proof}

\begin{lemma}[Expansion near infinity]\label{lem-B6} Let $-1<\nu<0$, and let $u\in C^2(\{|y|>R\})$ satisfy $|u|\leq C|y|^{\nu'}$ for some $\nu'<1$ and $P_0u=f$ there, where $f$ is continuous and $|f|\leq A|y|^{\nu-2}$. Then $u=u_\infty+O(|y|^{\nu})$ as $|y|\to\infty$, with $u_\infty$ constant.
\end{lemma}

\begin{proof}
Let $\chi$ be smooth, with $\chi=0$ on $\{|y|\leq2R\}$ and $\chi=1$ on $\{|y|\geq3R\}$. Then $F=P_0(\chi u)$ satisfies $|F|\leq A'(1+|y|)^{\nu-2}$, so by Lemma~\ref{lem-B4} the difference $\chi u-\mathcal G*F$ is annihilated by $P_0$ and is $O((1+|y|)^{\max(\nu',0)})$. By part (a) of Lemma~\ref{lem-B5}, it is a constant.
\end{proof}

\subsection{The background with a point removed}\label{ss-conical} Let $(\mathcal M_0,g_0,V_0)$ be one of the backgrounds, $p$ an interior point of the axis, and $w=\min\{\operatorname{dist}(\cdot,p),\delta\}$ the weight of Section~\ref{sec-approx}. By Theorem~\ref{thm-sdsnondeg} and Proposition~\ref{prop-dSnondeg}, the operator $L$ at $\fg_0$ satisfies
\begin{equation}\label{eq-smoothiso}
  L:C^{2,\alpha}(X)\to C^{0,\alpha}(X)\ \text{is an isomorphism.}
\end{equation}

\begin{proposition}\label{prop-conical} For $\nu\in(-1,0)$, the operator $L:C^{2,\alpha}_\nu(\mathcal M_0\setminus\{p\})\to C^{0,\alpha}_{\nu-2}(\mathcal M_0\setminus\{p\})$ is an isomorphism, and the norm of its inverse is bounded independently of $p$ in compact subsets of the interior of the axis.
\end{proposition}

\begin{proof}
If $Lu=0$ with $u\in C^{2,\alpha}_\nu$, then $u$ extends across $p$ by part (b) of Lemma~\ref{lem-B5}, and $u=0$ by \eqref{eq-smoothiso}. We prove the estimate by a blow-up argument. If the estimate $\|u\|_{C^{2,\alpha}_\nu}\leq C\|Lu\|_{C^{0,\alpha}_{\nu-2}}$ did not hold uniformly in $p$, there would be $p_n\to p_\infty$ and $u_n$ with $\|u_n\|_{C^{2,\alpha}_\nu}=1$ and $\|Lu_n\|_{C^{0,\alpha}_{\nu-2}}\to0$, and by Lemma~\ref{lem-B2} points $x_n$ with $w_n(x_n)^{-\nu}|u_n(x_n)|\geq c>0$. If $w_n(x_n)$ is bounded below, a subsequence converges in $C^2_{\rm loc}(\mathcal M_0\setminus\{p_\infty\})$ to a non-zero solution in $C^{2,\alpha}_\nu$, which contradicts injectivity. Otherwise, we rescale $g_0$-normal coordinates at $p_n$ by the factor $w_n(x_n)^{-1}$, and multiply $u_n$ by $w_n(x_n)^{-\nu}$. The limit is a non-zero solution of $L_{\rm fl}\tilde u=0$ on $\R^3\setminus\{0\}$ with $|\tilde u(y)|\leq|y|^\nu$, which contradicts Lemma~\ref{lem-middle}.

For existence, let $f\in C^{0,\alpha}_{\nu-2}$ and $f_n=\eta(nw)f$, with $\eta$ as in the proof of Lemma~\ref{lem-B5}~(b). Note that $f_n\in C^{0,\alpha}(X)$ and $\|f_n\|_{C^{0,\alpha}_{\nu-2}}\leq C\|f\|_{C^{0,\alpha}_{\nu-2}}$. Since $\nu<0$, $u_n=L^{-1}f_n$ lies in $C^{2,\alpha}_\nu$, with $\|u_n\|_{C^{2,\alpha}_\nu}\leq C\|f\|_{C^{0,\alpha}_{\nu-2}}$ by the estimate. A subsequence converges in $C^2_{\rm loc}(\mathcal M_0\setminus\{p\})$ to a solution of $Lu=f$ with the same bound.
\end{proof}

\subsection{The Schwarzschild end and uniformity in the parameters}\label{ss-AF} Let $(S,g_S,V_S)$ and $\fg_S$ be as in Section~\ref{ss-models}, with areal radius $\rho\geq2$ and shifted isotropic coordinates $y$ near infinity. There, we have $g_S-g_{\R^3}=O(\rho^{-1})$ and $V_S-1=O(\rho^{-1})$, with the corresponding bounds on derivatives, and the weight is $w=\rho$. The coefficients of the difference between $\omega\mapsto\div(\cL_\omega\fg_S)$ and $\omega\mapsto\div(\cL_\omega\fg_{\rm fl})$, and those of $L_S-L_{\rm fl}$, are $O(\rho^{-1})$ at second order, $O(\rho^{-2})$ at first order and $O(\rho^{-3})$ at zeroth order. Therefore, if $\omega$ and $u$ lie in $C^{2,\alpha}_{\nu'}$ near infinity, then
\begin{equation}\label{eq-perturbdecay}
  \div(\cL_\omega\fg_S)-\div(\cL_\omega\fg_{\rm fl}),\ (L_S-L_{\rm fl})u\in C^{0,\alpha}_{\nu'-3}\quad\text{near infinity.}
\end{equation}

\begin{lemma}\label{lem-B9} Let $\omega$ be a smooth $1$-form on $S$ with $\div(\cL_\omega\fg_S)=0$.
\begin{enumerate}[(a)]
\item If $|\omega|\leq C\rho^{\beta}$ and $|\nabla\omega|\leq C\rho^{\beta-1}$ for some $\beta<-\frac12$, then $\omega=0$.
\item If $\omega\in C^{2,\alpha}_{\nu'}(S)$ for some $\nu'<0$, then $\omega=0$.
\end{enumerate}
\end{lemma}

\begin{proof}
(a) We pair $\div(\cL_\omega\fg_S)$ with $\omega$ over $\{\rho\leq R\}$ and integrate by parts as in \eqref{eq-ibp}. The boundary term at $\rho=R$ is at most $CR^2\cdot R^{\beta-1}\cdot R^{\beta}\to0$, and therefore $\cL_\omega\fg_S=0$. That is, $\omega$ is dual to a Killing field of $\fg_S$, and $|\omega|\to0$ at infinity. Since $\fg_S$ is Ricci-flat, we obtain $\Delta\omega=-\Ric(\omega)=0$, and hence $\frac12\Delta|\omega|^2=|\nabla\omega|^2\geq0$. With $\tau$ of period $8\pi$, the Euclidean Schwarzschild manifold is complete without boundary, since the horizon is an interior surface, and by the maximum principle, $|\omega|^2\leq\limsup_\infty|\omega|^2=0$.

(b) We may assume $\nu'\in(-1,0)$. By \eqref{eq-perturbdecay}, $\div(\cL_\omega\fg_{\rm fl})=O(\rho^{\nu'-3})=O(\rho^{-11/4})$ near infinity. Applying Lemma~\ref{lem-B6} with $-\frac34$ in place of $\nu$, we obtain $\omega=\omega^\infty+O(\rho^{-3/4})$, and $\omega^\infty=0$ since $\omega\to0$. By Lemma~\ref{lem-B2}, we also have $|\nabla\omega|\leq C\rho^{-7/4}$, and so (a) applies.
\end{proof}

Finally, the constants in Sections~\ref{sec-sds}--\ref{sec-clusters} are uniform in the parameters, since they depend only on finitely many derivatives of the coefficients of the operators and on the inverses in \eqref{eq-smoothiso} and Proposition~\ref{prop-conical}, which are uniform for $p$ in a compact set.

\section{Error bounds in the balancing formula}\label{app-force} With $\eta_a$ as in the proof of Proposition~\ref{prop-balance} and $T_{\rm fl}$ as in \eqref{eq-Tfl}, we bound the terms on the right of \eqref{eq-pairingid}, using $\|u\|\leq C\varepsilon_m$, $|\gamma_a|\leq CD$, $D=(m/K)^{1/3}$, $r_1=m^{2/5}$ and $|\nu|<\frac1{20}$. Integrals without an indicated measure are taken with respect to $\tilde V\dd\mu_{\tilde g}$.

By Lemma~\ref{lem-quadratic} and \eqref{eq-normalisation}, the quadratic term is bounded by $Cm^{-|\nu|}\varepsilon_m^2\cdot m^{\nu}$. For the linear term we write $\int\ip{L_{\tilde\fg}u}{\eta_aT_a}=\int\ip{u}{L_{\tilde\fg}^*(\eta_aT_a)}$. The formal adjoint $L_{\tilde\fg}^*$ differs from $L_{\tilde\fg}$ by a zeroth order term bounded by $C|E|$, which contributes at most $C\|u\|\|E\|\int w_m^{2\nu-2}|\eta_aT_a|\leq Cm^{-2|\nu|}\varepsilon_m^2$.

It remains to bound $\int\ip{u}{L_{\tilde\fg}(\eta_aT_a)}$. Since $L_{\fg^{(a)}_{\rm in}}T_a=L^{(a)}_{\rm in}T_a+3T_a=3T_a$, we have
\[
  L_{\tilde\fg}(\eta_aT_a)=3\eta_aT_a+\eta_a(L_{\tilde\fg}-L_{\fg^{(a)}_{\rm in}})T_a+[L_{\tilde\fg},\eta_a]T_a .
\]
The first term contributes at most $C\|u\|\int_{|x_a|\leq\beta_0D}w_m^\nu|T_a|\leq C\|u\|mD^{1+\nu}$. In the second, the coefficients of $L_{\tilde\fg}-L_{\fg^{(a)}_{\rm in}}$ vanish on $\{|x_a|<r_1\}$, and on $\{r_1\leq|x_a|\leq\beta_0D\}$ those of order $2-j$ are bounded by $C|x|^{-j}$ times the bound $|\gamma_a||x|+|x|^2+m|x|^\nu+m^2|x|^{-2}+m^{5/3}|x|^{-1}$ on $|e_{{\rm in},a}|+|e_{{\rm out},a}|$ from \eqref{eq-Ginexp} and Lemmas~\ref{lem-Ba}, \ref{lem-mis} and~\ref{lem-Green}. The contribution of the second term is therefore at most
\begin{align*}
  C\|u\|m\int_{r_1}^{\beta_0D}t^{\nu-2}&\left(|\gamma_a|t+t^2+mt^\nu+m^2t^{-2}+m^{5/3}t^{-1}\right)\dd t\\
  &\leq C|\nu|^{-1}\|u\|m\left(|\gamma_a|r_1^{\nu}+D^{1+\nu}+mr_1^{2\nu-1}\right)\leq C\varepsilon_mm^{\frac43-\frac25|\nu|}.
\end{align*}

The commutator $[L_{\tilde\fg},\eta_a]T_a$ is supported where $|x_a|\sim D$, and there $|\nabla^jT_a|\leq CmD^{-2-j}$, so its contribution is at most $C\|u\|D^\nu\cdot mD^{-4}\cdot D^3=C\|u\|mD^{\nu-1}$. This is the largest of the error terms. It arises because $T_a$ is an approximate kernel element only at scales much smaller than $D$.

We decompose the error term as in Proposition~\ref{prop-error}. Since $T_a$ is trace-free with respect to $\fg^{(a)}_{\rm in}$, the inner product of $E_{{\rm in},a}=3\chi_{1,a}\fg^{(a)}_{\rm in}$ with $\eta_aT_a$ with respect to $\fg^{(a)}_{\rm in}$ vanishes, and replacing the inner product and the measure of $\fg^{(a)}_{\rm in}$ by those of $\tilde\fg$ on $\mathcal A_a$ changes the integral by at most $Cmr_1(|\gamma_a|r_1+r_1^2+mr_1^\nu+m^2r_1^{-2})\leq Cm^2$.

On $\mathcal A_a$, we have $|E_{{\rm c},a}|\leq Cr_1^{-2}|e_{{\rm in},a}-e_{{\rm out},a}|\leq C(|\gamma_a|r_1^{-1}+1)$ and $|T_a|\leq Cmr_1^{-2}$. Replacing the inner product and the measure by those of $\fg_{{\rm fl},a}$ has relative error $O(m/r_1+|\gamma_a|r_1+r_1^2)$, so it changes the integral by at most $C(m/r_1+|\gamma_a|r_1+r_1^2)\,m(|\gamma_a|+r_1)\leq Cm^{29/15}$, and replacing $T_a$ by $T_{\rm fl}$ changes it by at most $C(|\gamma_a|r_1^{-1}+1)m^2\leq Cm^{29/15}$ by \eqref{eq-Tfl}. In the flat integral, the commutator $[\mathrm D\Ein,\chi_{1,a}]$ contributes a factor $Cr_1^{-2}$ and $|T_{\rm fl}|\leq Cmr_1^{-2}$ on $\mathcal A_a$, which has volume $Cr_1^3$. Multiplying by the bounds $Cr_1^3D^{-1}$, $Cmr_1^\nu$ and $Cm^{5/3}r_1^{-1}$ for $e^{(3)}_a$, $m_a^{(0)}\Theta_{a,1}$ and $e_{{\rm mis},a}$, we obtain their rows. The term $E_{{\rm Q},a}$ is supported in $\mathcal A_a$ and contributes at most $Cm^2r_1^{-4}\cdot mr_1^{-2}\cdot r_1^3=Cm^{9/5}$.

Finally, on $U_a$, the terms $m_b^{(0)}(\mathrm D\Ein(\Theta_b)+3\Theta_b)$ in $E_{\rm out}$ are bounded by $CmD^{\nu-2}$ for $b\ne a$, and by $Cm|x_a|^{\nu-2}$ for $b=a$, by \eqref{eq-gaugedefect}. The terms of $Q_1$ that are quadratic in $m_a^{(0)}\Theta_a$ are $O(m^2|x_a|^{-4})$, the cross terms with the $m_b^{(0)}\Theta_b$, $b\ne a$, are $O\left(m^2\sum_{i+j=2}|x_a|^{-1-i}D^{-1-j}\right)$, and the terms quadratic in the latter are $O(m^2D^{-4})$. We obtain $|Q_1|\leq Cm^2(|x_a|^{-4}+D^{-2}|x_a|^{-2})$ there, and
\[
  \left|\int\ip{E_{\rm out}}{\eta_aT_a}\right|\leq C\int_{r_1}^{\beta_0D}\left(\frac m{t^{2-\nu}}+\frac m{D^{2-\nu}}+\frac{m^2}{t^4}+\frac{m^2}{D^2t^2}\right)\frac m{t^2}\,t^2\dd t
  \leq Cm^2r_1^{\nu-1}=Cm^{\frac85-\frac25|\nu|} .
\]

\section{The linearised equations in the mode decomposition}\label{app-modes} Let $\fg_0=f\dd\tau^2+\dd r^2/f+r^2\Omega$ with $f=1-2M/r-\Lambda r^2/3$, for any $M$ and $\Lambda$, and let $k$ be the mode \eqref{eq-mode} of degree $\ell$. Since the rotations of $S^2$ are isometries of $\fg_0$, the tensor $\mathrm D\Ein(k)+\Lambda k$, where $\mathrm D\Ein$ is the linearisation of the Einstein tensor at $\fg_0$, is again of the form \eqref{eq-mode}, and we write
\[
  \mathrm D\Ein(k)+\Lambda k=\mathcal E_{\tau\tau}\,fY\dd\tau^2+\mathcal E_{rr}\,f^{-1}Y\dd r^2+2\mathcal E_{r\vartheta}\,\dd r\,\dd Y
  +r^2\left(\mathcal E_\Omega\,Y\Omega+\mathcal E_{\rm tf}\,\mathrm{Hess}_\Omega Y\right),
\]
with functions $\mathcal E_{\tau\tau},\mathcal E_{rr},\mathcal E_{r\vartheta},\mathcal E_\Omega,\mathcal E_{\rm tf}$ of $r$. A direct computation from the Christoffel symbols of $\fg_0$,
\[
  \Gamma^r_{\tau\tau}=-\frac12ff',\qquad \Gamma^\tau_{\tau r}=\frac{f'}{2f},\qquad \Gamma^r_{rr}=-\frac{f'}{2f},\qquad
  \Gamma^r_{AB}=-rf\,\Omega_{AB},\qquad \Gamma^A_{rB}=\frac1r\delta^A_B ,
\]
using Legendre's equation $\Delta_{S^2}Y=-\ell(\ell+1)Y$ to eliminate the derivatives of $Y$ of order two and higher, gives, with $'=\dd/\dd r$,
\begin{align}
  \mathcal E_{\tau\tau}&=fJ''+\left(\frac{3f}r+\frac{f'}2\right)J'-\frac{\ell(\ell+1)-2}{2r^2}J-\frac fr B'-\left(\frac f{r^2}+\frac{f'}r+\frac{\ell(\ell+1)}{2r^2}\right)B\notag\\
  &\qquad+\ell(\ell+1)\left(\frac f{r^2}I'+\frac1{r^2}\left(\frac fr+\frac{f'}2\right)I-\frac f2G''-\left(\frac{3f}{2r}+\frac{f'}4\right)G'\right),
  \label{eq-Mtt}\\
  \mathcal E_{rr}&=\frac{2f}rA'-\frac{\ell(\ell+1)}{r^2}A+\left(\frac fr+\frac{f'}2\right)J'-\frac{\ell(\ell+1)-2}{2r^2}J-\left(\frac f{r^2}+\frac{f'}r\right)B\notag\\
  &\qquad+\ell(\ell+1)\left(\frac1{r^2}\left(\frac fr+\frac{f'}2\right)I-\left(\frac f{2r}+\frac{f'}4\right)G'\right),\label{eq-Mrr}\\
  \mathcal E_{r\vartheta}&=-A'+\left(\frac1r-\frac{f'}{2f}\right)A+\left(\frac1{2r}+\frac{f'}{4f}\right)B\notag\\
  &\qquad-\frac I{r^2}-\frac12J'+\frac12G',\label{eq-Mrth}\\
  \mathcal E_\Omega&=fA''+\left(\frac fr+\frac{3f'}2\right)A'-\frac{\ell(\ell+1)}{r^2}A-\left(\frac f{2r}+\frac{f'}4\right)B'
  -\left(\frac f{r^2}+\frac{f'}r+\frac{\ell(\ell+1)-2}{2r^2}\right)B\notag\\
  &\qquad+\frac f2J''+\left(\frac fr+\frac{f'}2\right)J'+\ell(\ell+1)\left(\frac f{r^2}I'+\frac{f'}{r^2}I-\frac f2G''-\left(\frac fr+\frac{f'}2\right)G'\right),\label{eq-MP}\\
  \mathcal E_{\rm tf}&=\frac1{r^2}\left(-A-\frac12B+fI'+f'I\right)\notag\\
  &\qquad-\frac f2G''-\left(\frac fr+\frac{f'}2\right)G'.\label{eq-MQ}
\end{align}
The equation $\mathrm D\Ein(k)+\Lambda k=0$ is equivalent to $\mathcal E_{\tau\tau}=\mathcal E_{rr}=\mathcal E_{r\vartheta}=0$ together with the angular equations, which are $\mathcal E_\Omega=\mathcal E_{\rm tf}=0$ for $\ell\geq2$, where $\mathrm{Hess}_\Omega Y$ is not a multiple of $Y\Omega$, and $\mathcal E_\Omega-\mathcal E_{\rm tf}=0$ for $\ell=1$, where $\mathrm{Hess}_\Omega Y=-Y\Omega$ and $G=0$. For $\ell=0$, where $Y=1$ and $I=G=0$, the equation $\mathcal E_{r\vartheta}=0$ is void and the angular equation is $\mathcal E_\Omega=0$.
\bibliographystyle{amsplain}

\end{document}